\documentclass[prd,aps,notitlepage,twocolumn,longbibliography,nofootinbib]{revtex4-1} 
\usepackage{amsfonts,amssymb,amsmath,mathrsfs,graphicx,xcolor,bm,mathtools,physics,orcidlink,url,revsymb}
\let\standardnot\not
\let\standardwidehat\widehat
\let\standardwidetilde\widetilde
\usepackage[mathx]{mathabx}
\let\not\standardnot
\let\widehat\standardwidehat
\let\widetilde\standardwidetilde
\definecolor{ultramarine}{rgb}{0.07, 0.04, 0.56}
\definecolor{cadmiumgreen}{rgb}{0.0, 0.42, 0.24}
\definecolor{indigo(dye)}{rgb}{0.0, 0.25, 0.42}
\usepackage{hyperref}
\hypersetup{
colorlinks=true,
citecolor=ultramarine,
linkcolor=cadmiumgreen,
urlcolor=indigo(dye),
}

\usepackage[whole]{bxcjkjatype}

\newcommand{\be}{\begin{equation}}  
\newcommand{\ee}{\end{equation}}

\renewcommand{\Re}{{\rm Re}\,}
\renewcommand{\Im}{{\rm Im}\,}

\newcommand{\res}{\operatorname*{Res}}
\newcommand{\sfconj}[1]{\widecheck{#1}}

\numberwithin{equation}{section}
\renewcommand{\theequation}{\arabic{section}.\arabic{equation}}

\begin{document}

\title{Matsubara modes of Kerr black holes:\\
Bounce radii and convergence thresholds}

\author{Hayato Motohashi\,\orcidlink{0000-0002-4330-7024}}
\affiliation{Department of Physics, Tokyo Metropolitan University, 1-1 Minami-Osawa, Hachioji, Tokyo 192-0397, Japan}


\begin{abstract}
We study the convergence of Matsubara mode sums arising from the horizon decomposition of the radial Teukolsky Green's function in Kerr spacetime.
We show that the convergence radius of the lower Matsubara sum at equal times and radii coincides with the bounce radius of the corresponding quasinormal modes (QNMs), under the assumption that the exponential growth rate of a horizon coefficient saturates an upper bound derived from a contour integral.
Numerical calculations for $s=-2$ and $m=2$ support both this assumption and the resulting equality of the radii on the prolate and oblate branches studied here.
When the source and observer both lie inside the bounce radius, the lower and upper Matsubara sums converge at nonnegative time differences below the QNM threshold, and the radial QNM sum converges above it.
In Schwarzschild spacetime, the future bouncing singularity sets the convergence boundary of the lower Matsubara sum, extending convergence beyond the previously proposed light-cone boundary.
\end{abstract}

\maketitle  

\tableofcontents

\section{Introduction}
\label{sec:intro}

The response of an asymptotically flat black hole to a weak perturbation typically consists of a prompt signal, quasinormal-mode (QNM) ringing~\cite{Berti:2009kk,Berti:2025hly}, and a late-time power-law tail~\cite{Price:1972pw}.
In the complex frequency plane, the QNM poles of the retarded Green's function give rise to ringing, while a branch cut extending from zero frequency gives rise to the tail~\cite{Leaver:1986gd,Andersson:1996cm}.
Separating the prompt signal from the QNM contribution requires knowing when the sum over QNM overtones converges, a question relevant to recent studies of the response in Schwarzschild~\cite{Su:2026fvj,Ma:2026qbq,DeAmicis:2026wqd} and Kerr~\cite{Su:2026gmp} spacetimes.
Higher overtones decay faster in time, but their amplitudes can grow exponentially with overtone number at a rate that depends on the source and observer positions.
It is important to clarify what sets the convergence threshold and how we can describe the response at earlier times.

For Schwarzschild, the QNM sum for the radial Green's function converges when the time difference between observation and emission exceeds $|r_*|+|r_*'|$~\cite{Casals:2011aa}, which reduces to $r_*+r_*'$ at large radii~\cite{Leaver:1986gd,Andersson:1996cm,Berti:2006wq}.
Here $r_*=r+2M\ln(r/2M-1)$ is the tortoise coordinate of the observer and $r_*'$ that of the source.
This threshold is the radial light travel time from the source to the observer via the so-called bounce radius $r_b\simeq 2.557M$, where $r_*=0$~\cite{Arnaudo:2025uos,DeAmicis:2026wqd,Arnaudo:2026tcy}.
This radius also enters the criterion for the onset of ringdown from a plunging particle~\cite{Kuntz:2026crc}.
For Kerr, the prolate and oblate QNM families have distinct bounce radii, identified both from the corresponding optical metrics~\cite{Arnaudo:2026gtd} and from the growth of highly damped QNM amplitudes~\cite{Ciattaglia:2026uie}.
The prolate radius also coincides with the intersection of an anti-Stokes line of the radial equation with the real axis in the high-overtone limit~\cite{Oshita:2026vxh}.

Recent work has sought to clarify the role of Matsubara modes in the prompt response.
Sums over Matsubara frequencies can describe part of the early response where the QNM expansion diverges, as found for the P\"oschl--Teller potential and for BTZ, Schwarzschild--de Sitter, and Schwarzschild black holes~\cite{Kuntz:2025gdq,Arnaudo:2025uos,Arnaudo:2026tcy}.
At a rotating horizon, the bosonic Matsubara condition~\cite{LeBellac1996} reads $\omega_n-m\Omega_{\rm H}=2\pi i n T_{\rm H}=i n\kappa_{\rm H}$, where $n$ is an integer and $T_{\rm H}$ is the Hawking temperature.
For Schwarzschild, the proposed convergence boundaries are set by a bouncing singularity and a light-cone singularity in complex time~\cite{Arnaudo:2026tcy}.
For Kerr, Matsubara modes are expected to complement QNMs near the horizon~\cite{Arnaudo:2026gtd}, but where the Matsubara sum converges remains an open question.

In Paper~I~\cite{Motohashi:2026mbn}, we derived the Matsubara residues of the horizon-normalized Kerr radial solutions and their connection coefficients at infinity.
In Paper~II~\cite{Motohashi:2026tmy}, we decomposed the radial Teukolsky Green's function into two horizon components, $G^{\rm in}$ and $G^{\rm out}$.
We call a Matsubara pole of either component together with its residue a Matsubara mode.
The two residues at each pole are opposite and cancel in the full Green's function.
Yet in the near-horizon representation, the frequency contours for the two components close in opposite half-planes and pick up different sets of poles.
The convergence of each residue sum is therefore essential.

In this paper, Paper~III, we investigate the convergence radius of the Matsubara sum for Kerr black holes and clarify that it coincides with the bounce radius of the corresponding QNMs.
We first consider a source and an observer at the same radius and time.
Using the exact residue formula of Paper~II, we study the large-index behavior of the lower Matsubara sequence analytically and numerically to locate its convergence radius.
We compare this radius with the QNM bounce radius for prolate and oblate angular branches.
We then allow the source and observer to differ in both radius and time.
By comparing the convergence regions of the upper and lower Matsubara sums with that of the radial QNM sum, we aim to determine where Matsubara modes could complement the QNM expansion near the horizon.
In the Schwarzschild limit, we revisit the proposed roles of the light-cone and bouncing singularities in setting the boundaries of Matsubara convergence~\cite{Arnaudo:2026tcy}.

The rest of the present paper is organized as follows.
Section~\ref{sec:setup} reviews the Matsubara poles and residues of Papers~I and II and the excitation factors of Paper~II.
Section~\ref{sec:convergence-radius} estimates the convergence radius numerically.
Section~\ref{sec:residue-estimate} derives and tests the leading-order estimate and examines the large-index behavior of the excitation factors.
Section~\ref{sec:bounce-thresholds} compares the Matsubara and QNM convergence regions and revisits the Schwarzschild limit.
Section~\ref{sec:con} concludes, and Appendix~\ref{app:residue-numerics} describes the numerical methods and checks.
We use $G=c=\hbar=k_{\rm B}=1$ and quote spins, radii, and times in units of $M$ and residues as $M^2\mathcal R_n$.
The dimensionless excitation factors of Sec.~\ref{sec:mm-excitation-review} coincide numerically with their values in units $2M=1$.

\section{Matsubara poles and residues}
\label{sec:setup}

We summarize the notation and briefly review the results of Paper~I~\cite{Motohashi:2026mbn} and Paper~II~\cite{Motohashi:2026tmy} that we use below.
We use the mode convention $e^{-i\omega t+im\phi}$.

\subsection{Radial equation and horizon components}
\label{sec:Teu}

For spin weight $s$, the radial Teukolsky equation in Boyer--Lindquist coordinates reads
\begin{align}
&\Delta^2 {}_sR_{\ell m}''+(s+1)\Delta\Delta'{}_sR_{\ell m}'+V{}_sR_{\ell m}=0,
\label{eq:Frob-polynomial-radial}
\end{align}
where
\begin{equation}
V=K^2-2is(r-M)K+(4is\omega r-\lambdabar)\Delta,
\end{equation}
with $\Delta=(r-r_+)(r-r_-)$, $r_\pm=M\pm\sqrt{M^2-a^2}$, $K=(r^2+a^2)\omega-ma$, and $\lambdabar={}_sA_{\ell m}(a\omega)+a^2\omega^2-2ma\omega$.
The angular eigenvalue starts from $\ell(\ell+1)-s(s+1)$ at $a\omega=0$ and is followed along a specified path, and all radial quantities are taken on the same sheet.
At fixed $a\ne0$, two classes of behavior occur for large $|a\omega|$ near the imaginary $a\omega$ axis~\cite{Berti:2005gp,Vickers:2022ivk},
\begin{align}
\begin{aligned}
 {}_sA_{\ell m}(a\omega)&=\order{|a\omega|} &&\text{(prolate)},\\
 {}_sA_{\ell m}(a\omega)&=-a^2\omega^2+\order{|a\omega|} &&\text{(oblate)},
\end{aligned}
 \label{eq:angular-branch-classes}
\end{align}
named after the spheroidal expansions they follow~\cite{Flammer:1957,Breuer:1977,Casals:2004zq,Berti:2005gp}; Ref.~\cite{Vickers:2022ivk} calls them normal and anomalous.

The horizon solutions behave as $R^{\rm in}\to\Delta^{-s}e^{-ikr_*}$ and $R^{\rm out}\to e^{ikr_*}$ for $r\to r_+$, with the corotating frequency $k=\omega-m\Omega_{\rm H}$, $\Omega_{\rm H}=a/(2Mr_+)$, and the surface gravity $\kappa_{\rm H}=(r_+-r_-)/[2(r_+^2+a^2)]$; the tortoise coordinate is
\be \label{eq:tortoise} r_* = r + \frac{2Mr_+}{r_+ - r_-}\ln\frac{r-r_+}{2M} - \frac{2Mr_-}{r_+ - r_-}\ln\frac{r-r_-}{2M}. \ee
With $d=r_+-r_-$ and $x=(r-r_+)/d$, the constant $C_{\rm H}=\lim_{r\to r_+}[r_*-(2\kappa_{\rm H})^{-1}\ln x]$ of the horizon normalization is
\begin{align}
C_\mathrm{H}=r_++2M\ln[d/(2M)].
\label{eq:CH-residue-normalization}
\end{align}

We denote by $B^{\rm inc}$ and $\sfconj B^{\rm ref}$ the amplitudes of the incoming wave $r^{-1}e^{-i\omega r_*}$ at infinity in $R^{\rm in}$ and $R^{\rm out}$, respectively.
Here, the spin-flip conjugation is defined by ${}_{s}\sfconj{B}^\mathrm{ref}_{\ell m}(\omega) \coloneqq \bigl[{}_{-s}{B}^\mathrm{ref}_{\ell m}(\omega^*)\bigr]^*$.
Paper~II splits the radial Green's function $G$, built from $R^{\rm in}$ and the solution $R^{\rm up}$ purely outgoing at infinity, into the horizon in/out components, $G=G^{\rm in}+G^{\rm out}$, with
\begin{equation}
 G^{\rm out}(r,r')=\frac{\Delta^s(r')\,R^{\rm out}(r_>)R^{\rm in}(r_<)}{2i(r_+^2+a^2)(\omega-\omega_s)},
 \label{eq:Ginout-2}
\end{equation}
where $r_>=\max(r,r')$, $r_<=\min(r,r')$, and $\omega_s=m\Omega_{\rm H}+is\kappa_{\rm H}$ is the central Matsubara frequency, at which the Wronskian of $R^{\rm in}$ and $R^{\rm out}$ vanishes.

\subsection{Matsubara lattice and exact residues}
\label{sec:pole}

The Matsubara frequencies $\omega_n=m\Omega_{\rm H}+in\kappa_{\rm H}$, $n\in\mathbb Z$, are those at which $k=2\pi inT_{\rm H}$, with the Hawking temperature $T_{\rm H}=\kappa_{\rm H}/(2\pi)$.
The spin weight divides them into the upper sequence, $n>s$, the central frequency, $n=s$, and the lower sequence, $n<s$; on the two sequences we use
\begin{equation}
 N\coloneqq|n-s|=j+1,
 \label{eq:N-of-n}
\end{equation}
with the sequence index $j=0,1,2,\ldots$.

At generic parameters, $R^{\rm in}$ has simple poles on the lower sequence and $R^{\rm out}$ on the upper one, so that both components have simple poles at all Matsubara frequencies.
If the angular eigenvalue and $R^{\rm up}$ are analytic on the chosen continuation and no other radial singularity is present, Paper~II shows that $G$ is holomorphic at $\omega_n\ne0$ when
\begin{equation}
 \begin{cases}
 B^{\rm inc}(\omega_n)\ne0 & (n\ge s),\\
 \sfconj B^{\rm ref}(\omega_n)\ne0 & (n<s,\ F_N^{(-)}\ne0),\\
 B^{\rm inc}(\omega_n)\ne0 & (n<s,\ F_N^{(-)}=0),
 \end{cases}
 \label{eq:holomorphy-conditions}
\end{equation}
with the Frobenius obstruction $F_N^{(-)}$ given below.
We assume these sufficient conditions throughout.

For $m\Omega_{\rm H}=0$, in particular at $a=0$, the lower-sequence frequencies with $n<0$ lie on the outgoing radial cut along the negative imaginary axis.
As in Paper~II, we define the residues on this cut by a lateral continuation.
The factorized expression \eqref{eq:main-residue-factorization} below involves only horizon quantities.

The residues of the two components are then opposite,
\begin{equation}
 \res_{\omega=\omega_n}G^{\rm in}=-\res_{\omega=\omega_n}G^{\rm out},
 \label{eq:sector-opposite-residues}
\end{equation}
and we write $\mathcal R_n(r_{\rm o},r_{\rm s})\coloneqq\res_{\omega=\omega_n}{}_sG^{\rm out}_{\ell m}(r_{\rm o},r_{\rm s})$ for the observer and source radii $r_{\rm o}$ and $r_{\rm s}$.

At $\omega_n$ with $n\ne s$, the horizon exponents differ by $N$.
The solution with the larger exponent, $R^{\rm reg}_n=R^{\rm in}(\omega_n,r)$ for $n>s$ and $R^{\rm out}(\omega_n,r)$ for $n<s$, is regular in frequency; at the central frequency, $R^{\rm reg}_s=R^{\rm in}(\omega_s,r)=d^{-2s}e^{2s\kappa_{\rm H}C_{\rm H}}R^{\rm out}(\omega_s,r)$.
The residue of the other solution, obtained in Paper~I~\cite{Motohashi:2026mbn}, is a multiple of the regular one.
Namely, in the normalization of Paper~II~\cite{Motohashi:2026tmy},
\begin{align}
 \res_{\omega=\omega_n}R^{\rm out}
 &=\frac{i\kappa_{\rm H}}{N}d^{2s}e^{-2n\kappa_{\rm H}C_{\rm H}}F_N^{(+)}R^{\rm reg}_n(r) &&(n>s),\notag\\
 \res_{\omega=\omega_n}R^{\rm in}
 &=-\frac{i\kappa_{\rm H}}{N}d^{-2s}e^{2n\kappa_{\rm H}C_{\rm H}}F_N^{(-)}R^{\rm reg}_n(r) &&(n<s).
 \label{eq:radial-solution-residues}
\end{align}

The coefficient $F_N^{(\pm)}$ is the Frobenius obstruction of Paper~II, defined from the horizon series $R^{\rm in}=d^{-2s}e^{-2ikC_{\rm H}}e^{i\vartheta}x^{\sigma_{\rm in}}\sum_pc_p^{\rm in}x^p$ and $R^{\rm out}=e^{i\vartheta}\sum_pc_p^{\rm out}x^p$.
The extra exponent in the ingoing series is the difference between the ingoing and outgoing horizon exponents.
We fix the common phase by $\dd\vartheta/\dd r=K/\Delta$ and $\vartheta-(k/2\kappa_{\rm H})\ln x\to kC_{\rm H}$ at the horizon.
The series coefficients determine the obstruction.
It can be computed by 
\begin{equation}
\begin{aligned}
 F_N^{(+)}&\coloneqq\left. g(N-1)\,c_{N-1}^{\rm out}+h(N-1)\,c_{N-2}^{\rm out} \right|_{\omega=\omega_{n>s}},\\
 F_N^{(-)}&\coloneqq\left. g(-1)\,c_{N-1}^{\rm in}+h(-1)\,c_{N-2}^{\rm in} \right|_{\omega=\omega_{n<s}},
 \label{eq:main-obstruction}
\end{aligned}
\end{equation}
with the recurrence relation 
\begin{equation}
 I(\rho^A+p+1)\,c_{p+1}^A+g(p+\sigma_A)\,c_p^A+h(p+\sigma_A)\,c_{p-1}^A=0,
 \label{eq:main-Frobenius-recurrence}
\end{equation}
where $A\in\{{\rm in},{\rm out}\}$, $\bar A$ is the other member of the pair, $c_0^A=1$, $c_{-1}^A=0$, and $\sigma_A\coloneqq\rho^A-\rho^{\rm out}$. The indicial polynomial is
\begin{equation}
 I(\alpha)\coloneqq(\alpha-\rho^{\rm in})(\alpha-\rho^{\rm out}),
\end{equation}
with the exponents 
\begin{equation}
\rho^{\rm in}=-s-\frac{ik}{2\kappa_{\rm H}},\qquad
\rho^{\rm out}=\frac{ik}{2\kappa_{\rm H}},
\label{eq:exponents}
\end{equation}
and
\begin{equation}
\begin{aligned}
 &g(u)=u(u+2s+1)+2i\omega r_+(2u+2s+1)-\lambdabar,\\
 &h(u)=2i\omega d\,(u+2s).
\end{aligned}
\end{equation} 
On either sequence at $\omega_n$, the Frobenius denominator $I(\rho^A+p)=p(p+\rho^A-\rho^{\bar A})$ for the smaller exponent vanishes at $p=N=|n-s|$.
The remaining terms of the recurrence at $p=N-1$ give the obstruction.
If the obstruction is nonzero, $c_N^A$ has a simple pole in frequency whose residue is fixed by the obstruction.
If the obstruction vanishes, the candidate pole is removable in the absence of other singularities.

With these residues and the pole of \eqref{eq:Ginout-2} at the central frequency, the residues of $G^{\rm out}$ can be written exactly as~\cite{Motohashi:2026tmy}
\begin{equation}
\begin{split}
 \mathcal R_n(r_\mathrm{o},r_\mathrm{s})
 &\coloneqq \res_{\omega=\omega_n}G^{\rm out}(r_\mathrm{o},r_\mathrm{s})\\
 &={}-\frac{i\Delta^s(r_{\rm s})}{2(r_+^2+a^2)}
 R^{\rm reg}_n(r_{\rm o})R^{\rm reg}_n(r_{\rm s})\\
 &\times\begin{cases}
 d^{2s}e^{-2n\kappa_{\rm H}C_{\rm H}}F_N^{(+)}/N^2 & (n>s),\\
 d^{2s}e^{-2n\kappa_{\rm H}C_{\rm H}} & (n=s),\\
 d^{-2s}e^{2n\kappa_{\rm H}C_{\rm H}}F_N^{(-)}/N^2 & (n<s).
 \end{cases}
\end{split}
 \label{eq:main-residue-factorization}
\end{equation}

\pagebreak
\subsection{Matsubara excitation factors}
\label{sec:mm-excitation-review}

Paper~II~\cite{Motohashi:2026tmy} defines two excitation factors for the same residue.
With the horizon normalization of $R^{\rm reg}_n$ in Sec.~\ref{sec:pole}, we write
\begin{equation}
 \mathcal R_n=-i\Delta^s(r_{\rm s})\bar{\mathcal B}_nR^{\rm reg}_n(r_{\rm o})R^{\rm reg}_n(r_{\rm s}).
 \label{eq:mm-horizon-factor}
\end{equation}
Thus \eqref{eq:main-residue-factorization} determines $\bar{\mathcal B}_n$ from horizon data alone.
Let $D_n$ be the coefficient of the outgoing wave $r^{-2s-1}e^{i\omega_n r_*}$ in $R^{\rm reg}_n$ at infinity.
In the notation of Paper~II,
\begin{equation}
 D_n=\begin{cases}
 B^{\rm ref}(\omega_n) & (n\ge s),\\
 \sfconj B^{\rm inc}(\omega_n) & (n<s).
 \end{cases}
\end{equation}
For finite, nonzero $D_n$, the mode $\Phi_n=R^{\rm reg}_n/D_n$ has unit outgoing amplitude at infinity.
The corresponding excitation factor satisfies
\begin{align}
 \mathcal R_n&=-i\Delta^s(r_{\rm s})\mathcal B_n\Phi_n(r_{\rm o})\Phi_n(r_{\rm s}),
 \label{eq:mm-infinity-factor}\\
 \mathcal B_n&=D_n^2\bar{\mathcal B}_n.
 \label{eq:mm-factor-relation}
\end{align}

The dimensions of $\bar{\mathcal B}_n$ and $D_n$ depend on whether $R^{\rm reg}_n$ is normalized as $R^{\rm in}$ or $R^{\rm out}$ at the horizon.
Following Paper~II, we define the dimensionless quantities
\begin{align}
 \mathscr B_n&\coloneqq(2M)^{-2s}\mathcal B_n,
 \label{eq:mm-excitation-dimensionless}\\
 \bar{\mathscr B}_n&\coloneqq
 \begin{cases}
 (2M)^{2-2s}\bar{\mathcal B}_n & (n\ge s),\\
 (2M)^{2+2s}\bar{\mathcal B}_n & (n<s),
 \end{cases}
 \label{eq:mm-horizon-excitation-dimensionless}\\
 \mathscr D_n&\coloneqq
 \begin{cases}
 (2M)^{-1}D_n & (n\ge s),\\
 (2M)^{-1-2s}D_n & (n<s).
 \end{cases}
 \label{eq:mm-amplitude-dimensionless}
\end{align}
In both cases, \eqref{eq:mm-factor-relation} gives
\begin{equation}
 \mathscr B_n=\mathscr D_n^2\bar{\mathscr B}_n.
 \label{eq:mm-excitation-dimensionless-relation}
\end{equation}

\section{Growth of the residues and the convergence radius}
\label{sec:convergence-radius}

The cancellation \eqref{eq:sector-opposite-residues} concerns each pole separately.
Whether the residues of one horizon component can be summed over the Matsubara index is a separate, large-index question.
In this section, we examine it for the equal-radius residues $\mathcal R_n(r,r)$ of the lower sequence, $n=s-N$, with $s=-2$ and $m=2$.
We compute the residues numerically, estimate their exponential growth rate in $N$ at fixed radius, and locate the radius at which this rate changes sign. By the root test, this radius bounds the region of convergence of the sum.
The analytical estimate of the same radius is given in Sec.~\ref{sec:residue-estimate}, and Sec.~\ref{sec:bounce-thresholds} compares it with the bounce radii~\cite{Arnaudo:2026gtd,Ciattaglia:2026uie} of the QNM convergence and discusses the time thresholds.
Table~\ref{tab:radii} lists the radii that appear in Secs.~\ref{sec:convergence-radius}--\ref{sec:bounce-thresholds}.
We used our Julia package \texttt{KerrSpectrum.jl}~\cite{KerrSpectrum}, developed in Refs.~\cite{Motohashi:2024fwt,Motohashi:2026tmy}, to compute the Teukolsky residues $\mathcal R_n$, the leading-order rate and convergence radius of Sec.~\ref{sec:residue-estimate}, and the time thresholds of Sec.~\ref{sec:bounce-thresholds}.

\begin{table}[t]
\caption{Radii used in Secs.~\ref{sec:convergence-radius}--\ref{sec:bounce-thresholds}.}
\label{tab:radii}
\begin{ruledtabular}
\begin{tabular}{lp{0.8\columnwidth}}
Symbol & Meaning\\
\hline
$r_0$ & Zero of the limiting rate $\gamma(r)$ of Eq.~\eqref{eq:limiting-rate}\\
$\widehat r_0(j)$ & Zero of the single-index rate of Eq.~\eqref{eq:single-index-rate}\\
$r_\infty$ & Zero of the rate fitted with Eq.~\eqref{eq:fixed-radius-fit}; numerical estimate of $r_0$\\
$r_b$ & Leading-order estimate of $r_0$, Eq.~\eqref{eq:bounce-radii}; bounce radius\\
$r_t$ & Critical points of $\mathcal X$ on the critical level curve: $r_c$ and $\bar r_c$ (prolate), $\pm ia$ (oblate)\\
\end{tabular}
\end{ruledtabular}
\end{table}

\subsection{Growth rate of the residues and the root test}
\label{sec:growth-rate}

We now examine the convergence of the Matsubara mode sum.
The imaginary parts of the upper and lower Matsubara frequencies tend to $\pm\infty$ with the sequence index $j$.
While the Matsubara residues of $G^{\rm out}$ and $G^{\rm in}$ cancel as in \eqref{eq:sector-opposite-residues}, so that the full Green's function is holomorphic at the Matsubara frequencies, whether the residues of one horizon component converge or diverge when summed over the infinite number of Matsubara modes is a separate question.
Without loss of generality, we focus on the Green's function component $G^{\rm out}$, study its residues $\mathcal R_n(r_{\rm o},r_{\rm s})$ on the lower Matsubara sequence, and examine the convergence of their sum.

For a general infinite series $\sum_{N=1}^\infty a_N$, Cauchy's root test considers
\begin{equation}
L= \limsup_{N\to\infty}|a_N|^{1/N},
\end{equation}
and states that the series converges absolutely if $L<1$ and diverges if $L>1$. The test is inconclusive if $L=1$.
Equivalently, the series converges if $\limsup_{N\to\infty}N^{-1}\ln|a_N|<0$ and diverges if it is positive.

Therefore, as the Matsubara convergence criterion, we focus on the exponential growth rate of the residues of the Green's function.
We estimate it at fixed radius and locate the radius at which this rate changes sign.
At equal exterior radii $r_{\rm o}=r_{\rm s}=r$, we define the limiting rate as
\begin{equation}
 \gamma(r)=\limsup_{N\to\infty}\frac{1}{N}
       \ln\left|M^2\mathcal R_{s-N}(r,r)\right|,
 \label{eq:limiting-rate}
\end{equation}
where $M^2\mathcal R_n$ is dimensionless in the normalization \eqref{eq:main-residue-factorization}.

For $t_{\rm o}=t_{\rm s}$, by the root test, the Matsubara sum converges when the rate $\gamma(r)$ is negative and diverges when it is positive; a candidate boundary is a zero of $\gamma(r)$, which we denote by $r_0$.
For $t_{\rm o}\ne t_{\rm s}$, including a factor $e^{-i\omega_n(t_{\rm o}-t_{\rm s})}$ shifts the rate by $-\kappa_{\rm H}(t_{\rm o}-t_{\rm s})$.
Therefore, the Matsubara sum convergence region is determined by 
\begin{equation}
\gamma(r)<\kappa_{\rm H}(t_{\rm o}-t_{\rm s}).
\end{equation}
Note that this test does not determine the behavior on the boundary or establish the cut and closing-arc contributions to an inverse transform.

A single residue already provides a finite-index version of this rate,
\begin{equation}
 \gamma_N^{\rm raw}(r)=\frac{1}{N}
       \ln\left|M^2\mathcal R_{s-N}(r,r)\right|,
 \label{eq:single-index-rate}
\end{equation}
whose zero we denote by $\widehat r_0(j)$ with $N=j+1$ and call the single-index zero.
The normalization is held fixed as $j$ changes.
At finite index, multiplying the dimensionless residue by a constant shifts $\gamma_N^{\rm raw}$ by the logarithm of that constant divided by $N$, although it leaves the limiting rate unchanged.
Thus, $\widehat r_0$ is a finite-index diagnostic, not an exact convergence boundary.
We address this correction in Sec.~\ref{sec:fixed-radius-rate} by fitting the residues as functions of $N$ at fixed radius.

Below, we investigate the convergence of the Matsubara sum by examining the Green's function residues.
One may expect that the convergence could be tested by examining the excitation factors in Sec.~\ref{sec:mm-excitation-review} at large $|n|$, rather than the residues of the Green's function themselves.
Neither excitation factor in Sec.~\ref{sec:mm-excitation-review} alone determines the convergence radius.
In \eqref{eq:mm-horizon-factor} and \eqref{eq:mm-infinity-factor}, the two radial functions can contribute exponentially to the residue as $N$ increases.
Even though $\bar{\mathcal B}_n$ determines the growth rate $\Gamma_F$ of the horizon obstruction (see Sec.~\ref{sec:horizon-factors}), it does not capture this radial contribution.
We set $r_{\rm o}=r_{\rm s}=r$ so that both mode functions contribute the same exponential rate. Fitting the full residue at each $r$ then gives an estimate of $\gamma(r)$ and its zero without assuming the large-$N$ form of the radial solution derived in Sec.~\ref{sec:residue-estimate}.
This calculation requires no connection to infinity. 
We estimate $|D_n|$ separately in Sec.~\ref{sec:horizon-factors} to study the infinity-normalized excitation factor.

\subsection{Angular eigenvalue sequences and numerical evaluation}
\label{sec:angular-branches}

Before proceeding, let us clarify the angular eigenvalue branches.
To evaluate the residues on the lower Matsubara sequence $n=s-N$, we first need the angular eigenvalue $A={}_sA_{\ell m}$ at each $c=a\omega_{s-N}$.
We fix $s=-2$ and $m=2$ and sample $a/M=0,0.1,\ldots,0.9,0.99$.
At $a=0$ we use the spherical $\ell=2$ eigenvalue.
For each nonzero spin we consider two angular eigenvalue sequences at the same lower Matsubara frequencies, one prolate and one oblate.
The two asymptotic classes of \eqref{eq:angular-branch-classes} also distinguish two families of highly damped QNMs~\cite{Keshet:2007nv,Keshet:2007be,Keshet:2012uq}.

For the prolate sequence, we continue the spherical $\ell=2$ eigenvalue from $c=0$ along the imaginary axis and then parallel to the real axis to the required value of $c$.
We then follow the eigenvalue from one sampled index to the next.
For the oblate sequence, we select a particular member of the class with
\begin{equation}
 A=-c^2-2c+\order{1}.
 \label{eq:oblate-branch}
\end{equation}
For this sequence, we solve the angular equation independently at each sampled frequency, starting the root search at $-c^2-2c+3$.
For both sequences we use the asymptotic behavior only to guide the search and evaluate the residues with the numerical eigenvalues.

We checked whether the oblate eigenvalues selected using \eqref{eq:oblate-branch} belong to a single analytic branch.
The selected root was isolated in all nine spectra examined.
At $a/M=0.3$, $0.7$, and $0.9$, we also followed the root from $j=200$ to $j=800$ in steps of five and recovered the independently selected eigenvalue at every step.
These checks support the branch identification over the tested range (Appendix~\ref{app:angular-eigenvalues}).

A separate question is which spherical label $\ell$ to assign to a branch.
Continuation around exceptional points in the complex $c$ plane can exchange eigenvalues~\cite{Casals:2016soq,Su:2026gmp}.
At the same three spins and $j=200$, continuing first along the imaginary axis and then parallel to the real axis connects the prolate and oblate eigenvalues to $\ell=2$ and $\ell=3$, respectively.
Reversing the order of these two steps interchanges the labels (Appendix~\ref{app:angular-eigenvalues}).
Thus, interpreting a residue sum as that of a fixed-$\ell$ component ${}_sG_{\ell m}^{\rm out}$ requires specifying the continuation path.
We label the sequences by their asymptotic class and compare each convergence radius with the bounce radius of the same class in Sec.~\ref{sec:optical-comparison}.

With the angular eigenvalue fixed, we compute the obstruction $F_N^{(-)}$ in multiple-precision arithmetic using $N-1$ steps of the recurrence \eqref{eq:main-Frobenius-recurrence}.
Starting from the horizon series, we continue the regular solution to a grid of exterior radii by successive Taylor expansions of the radial equation.
We then evaluate $\mathcal R_{s-N}(r,r)$ from \eqref{eq:main-residue-factorization}.
For each sampled index, we interpolate the rate $\gamma_N^{\rm raw}(r)$ of \eqref{eq:single-index-rate} with a cubic spline to locate its zero $\widehat r_0(j)$.
In every case the sampled rate increases with $r$, and the spline has exactly one zero within the grid interval (Appendix~\ref{app:residue-evaluation}).
Appendix~\ref{app:residue-numerics} gives the numerical details and accuracy checks.

\subsection{Fixed-radius estimate of the limiting rate}
\label{sec:fixed-radius-rate}

A power-law prefactor in the residue produces a logarithmic correction to the finite-index rate $\gamma_N^{\rm raw}(r)$.
To determine its effect and to remove it, consider the working asymptotic model for large $N$
\begin{equation}
 |M^2\mathcal R_{s-N}(r,r)|
 =C(r)N^{\beta(r)}e^{N\gamma(r)}[1+\order{N^{-1}}].
 \label{eq:residue-model}
\end{equation}
Here $C(r)>0$, $\beta(r)$, and $\gamma(r)$ are smooth real functions, and the remainder is assumed uniform in a neighborhood of a simple zero $r_0$ of $\gamma(r)$, with $\gamma'(r_0)\ne0$.
The spin and angular branch are held fixed as $N\to\infty$.

Note that \eqref{eq:residue-model} is a working assumption, not a derived asymptotic form.
It excludes two possibilities: a modulus of the residue that oscillates with $N$ with a relative amplitude that does not decrease, as would occur if two critical points contributed to $F_N^{(-)}$ with comparable magnitudes and an $N$-dependent relative phase (Sec.~\ref{sec:obstruction-bound}), and residues that vanish at infinitely many indices, $F_N^{(-)}=0$.
In the sampled data of the lower sequence, the obstruction does not vanish and its oscillation is weak (Appendix~\ref{app:fit-checks}).

Taking the logarithm of \eqref{eq:residue-model} gives
\begin{equation}
 \gamma_N^{\rm raw}(r)=\gamma(r)+\frac{\beta(r)\ln N+\ln C(r)}{N}+\order{N^{-2}}.
 \label{eq:log-rate-correction}
\end{equation}
Thus, even an accurately computed residue at large $N$ retains a contribution from its prefactor.
The prefactor displaces the single-index zero $\widehat r_0$.
Setting $\gamma_N^{\rm raw}(\widehat r_0)=0$ in \eqref{eq:log-rate-correction} and expanding $\gamma(r)$ to first order around its simple zero $r_0$ gives
\begin{equation}
 \widehat r_0-r_0\simeq-\frac{\beta(r_0)\ln N+\ln C(r_0)}{N\gamma'(r_0)}.
 \label{eq:zero-displacement}
\end{equation}
The displacement decreases only as $\ln N/N$, depends on the normalization through $C$, and is large where $\gamma'$ is small.
In our data the slope $\gamma'(r_0)$ of the rate at its zero decreases from about $2.3/M$ at $a=0$ to about $0.41/M$ at $a/M=0.99$, so the single-index zeros are least accurate near extremality.

\begin{figure*}[t]
 \centering
 \includegraphics[width=.96\textwidth]{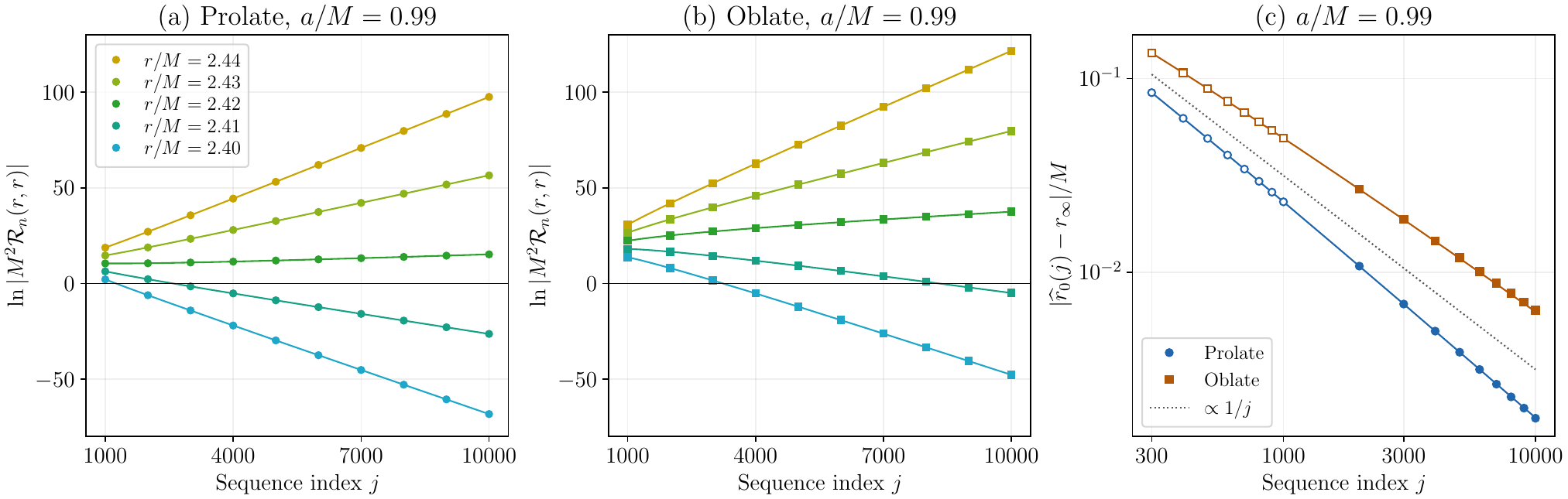}
 \caption{Fixed-radius estimate of the rate at $a/M=0.99$ for the lower Matsubara sequence.
 (a) Residues $\mathcal R_n(r,r)$, $n=s-j-1$, plotted as $\ln|M^2\mathcal R_n(r,r)|$, on the prolate branch at five radii versus the sequence index $j$; curves are the three-parameter fits \eqref{eq:fixed-radius-fit} with $N=j+1$.
 (b) The same on the oblate branch, at the same radii and with the same colors.
 Well below $r_\infty$, the residue magnitude decreases with $j$, and well above $r_\infty$, it increases; whether it exceeds unity at a given index is controlled by the prefactor.
 (c) Distance of the single-index zeros $\widehat r_0(j)$ from $r_\infty$ for both branches, on logarithmic scales.
 Open symbols are the indices $j=300,400,\ldots,1000$ and filled symbols $j=2000,3000,\ldots,10000$; the curves are the zeros predicted by the fit \eqref{eq:fixed-radius-fit} to the log moduli of the residues at the indices indicated by the open symbols alone, and the dotted line is proportional to $1/j$.}
 \label{fig:fixed-radius-rate}
\end{figure*}

We therefore do not extrapolate the displaced zeros.
Instead, we determine the prefactor at each radius.
Multiplying \eqref{eq:log-rate-correction} by $N$ gives, at fixed $r$,
\begin{align}
 \ln\left|M^2\mathcal R_{s-N}(r,r)\right|
 ={}&\gamma(r)N+\beta(r)\ln N\notag\\
    &+\ln C(r)+\order{N^{-1}},
 \label{eq:fixed-radius-fit}
\end{align}
which is linear in the three unknowns $\gamma(r)$, $\beta(r)$, and $\ln C(r)$.
At each grid radius we obtain them from an unweighted least-squares fit of \eqref{eq:fixed-radius-fit} to the ten residues with $j=1000,2000,\ldots,10000$, where $N=j+1$, using the same indices and model at every spin and on both angular branches.
The fitted $\gamma(r)$ increases monotonically on the grid in every case, and its zero, located by the same radial interpolation as before, defines our estimate $r_\infty$ of the limiting radius $r_0$.
The radius is thus still obtained from a zero; $r$ is held fixed only while the dependence on $N$ is fitted.
A constant rescaling of the residue changes only the fitted $\ln C(r)$, so $r_\infty$ does not depend on the normalization.

Figure~\ref{fig:fixed-radius-rate} illustrates the procedure at $a/M=0.99$, where the displacement \eqref{eq:zero-displacement} is largest.
On the prolate branch the fit gives $\beta\simeq -1.02$ and $\ln C\simeq 16.7$ near the zero of $\gamma$.
At $r/M=2.41$ the residue therefore still exceeds unity at $j=2000$, although it decreases steadily with $j$: this radius lies on the convergent side of $r_\infty/M=2.418102$, whereas the single-index zero is $\widehat r_0/M=2.3950$ at $j=1000$ and $2.4163$ at $j=10000$.
At $r/M=2.42$ the fitted rate is positive, $\gamma\simeq8\times10^{-4}$, but the fitted right-hand side of \eqref{eq:fixed-radius-fit} increases with $N$ only for $N\gtrsim1300$, where $\gamma$ outweighs $|\beta|/N$; separating these two contributions relies on the form of \eqref{eq:fixed-radius-fit}.
The zeros of the fitted right-hand side of \eqref{eq:fixed-radius-fit} reproduce the ten single-index zeros within $2.0\times10^{-6}M$ on both branches.

The logarithmic derivative of \eqref{eq:zero-displacement},
\begin{equation}
 \frac{\dd\ln|\widehat r_0-r_0|}{\dd\ln N}
 \simeq-1+\frac{\beta(r_0)}{\beta(r_0)\ln N+\ln C(r_0)},
 \label{eq:displacement-slope}
\end{equation}
is useful in numerical work: it gives the slope with which the distance of the single-index zeros from $r_0$ decreases on logarithmic scales [Fig.~\ref{fig:fixed-radius-rate}(c)]; Appendix~\ref{app:fit-checks} compares it with the data.

The form \eqref{eq:residue-model} is supported by further checks, described in Appendix~\ref{app:residue-numerics}: the fit to the indices $j\le1000$ alone predicts the single-index zero at $j=10000$ within $1.4\times10^{-4}M$, and raising the lowest fitted index changes $r_\infty$ by at most $1.6\times10^{-5}M$.

\section{Leading-order estimate of the convergence radius}
\label{sec:residue-estimate}

The radius $r_\infty$ in Sec.~\ref{sec:convergence-radius} is a numerical estimate of the convergence radius.
We now estimate the same radius analytically, at leading order in $1/N$, from the exact residue formula \eqref{eq:main-residue-factorization} obtained in Paper~II.
The estimate is presented in Secs.~\ref{ssec:rate-decomposition}--\ref{sec:convergence-estimate}, and Sec.~\ref{sec:optical-comparison} tests the estimate numerically.
Table~\ref{tab:estimate-steps} lists its steps with their status and with the numerical tests.

\begin{table*}[t]
\caption{Steps of the leading-order estimate of Sec.~\ref{sec:residue-estimate}, their status, and the numerical tests of Sec.~\ref{sec:optical-comparison}.
The quoted bounds on the differences apply across the sampled spins and both angular sequences.
For the slope and radius we quote relative differences, defined here and below as $|\mathrm{fit}/\mathrm{prediction}-1|$.
For the obstruction rate the bound applies to both absolute and relative differences.}
\label{tab:estimate-steps}
\begin{ruledtabular}
\begin{tabular}{p{0.36\textwidth}p{0.26\textwidth}p{0.31\textwidth}}
Step & Status & Numerical test\\
\hline
Decomposition of the rate, Eq.~\eqref{eq:rate-split} & Exact & \\
Growth of the regular solution, Eqs.~\eqref{eq:regular-growth}, \eqref{eq:rate-slope} & Leading order in $1/N$ & Slope of the fitted rate, within $6\times10^{-6}$\\
Contour representation of $F_N^{(-)}$, Eq.~\eqref{eq:obstruction-contour} & Exact & \\
Bound on the rate of $F_N^{(-)}$, Eq.~\eqref{eq:obstruction-bound} & Assumed form of $Q_N$ on the level curves & \\
Equality in Eq.~\eqref{eq:obstruction-bound} & Assumed & Fitted $\Gamma_F$, within $1.5\times10^{-5}$\\
Convergence radius $r_b$, Eq.~\eqref{eq:bounce-radii} & Follows from the steps above & $r_\infty$ against $r_b$, within $3\times10^{-6}$\\
\end{tabular}
\end{ruledtabular}
\end{table*}

\subsection{Exact decomposition of the rate}
\label{ssec:rate-decomposition}

For the estimate, we normalize the regular solution of the lower Matsubara sequence, $\omega_{s-N}$ with $N=1,2,\ldots$, to unit leading coefficient at the horizon,
\begin{equation}
\begin{aligned}
 Q_N(r)&\coloneqq e^{n\kappa_{\rm H}C_{\rm H}}R^{\rm out}(\omega_n,r)\\
 &=x^{(N-s)/2}[1+\order{x}].
\end{aligned}
 \label{eq:main-regular-series}
\end{equation}
In terms of $Q_N$, the residue formula \eqref{eq:main-residue-factorization} reads
\begin{equation}
 \mathcal R_{s-N}(r_{\rm o},r_{\rm s})=-i\frac{\Delta^s(r_{\rm s})\,d^{-2s}}
 {2(r_+^2+a^2)N^2}F_N^{(-)}
 Q_N(r_{\rm o})Q_N(r_{\rm s}),
 \label{eq:residue-factorization-HN}
\end{equation}
in which the constant of the tortoise coordinate no longer appears.
At equal radii $r_{\rm o}=r_{\rm s}=r$, \eqref{eq:residue-factorization-HN} gives
\begin{align}
 &\ln\left|M^2\mathcal R_{s-N}(r,r)\right|
 =\ln|F_N^{(-)}|+2\ln|Q_N(r)|\notag\\
    &\qquad \qquad -2\ln N+\ln\left|\frac{M^2\Delta^s(r)\,d^{-2s}}{2(r_+^2+a^2)}\right|,
 \label{eq:rate-split}
\end{align}
where the last term does not depend on $N$.
This relation is exact.

The second, $r$-dependent contribution in \eqref{eq:rate-split} follows from the radial equation.
At $\omega=\omega_{s-N}$ one has $i\omega=N\kappa_{\rm H}+\order{1}$.
Keeping the terms of order $N^2$ in \eqref{eq:Frob-polynomial-radial}, with $A=\order{c}$ on the prolate branch and $A=-c^2+\order{c}$ on the oblate branch, gives $(R'/R)^2\simeq N^2\kappa_{\rm H}^2(\dd \mathcal X/\dd r)^2$; the first-derivative term of \eqref{eq:Frob-polynomial-radial} contributes at relative order $1/N$.
Here, 
\begin{equation}
 \mathcal X=
 \begin{cases}
      x_* & \text{(prolate)},\\
      r_* & \text{(oblate)},
 \end{cases}
\end{equation}
where $r_*$ is the usual tortoise coordinate~\eqref{eq:tortoise} satisfying $\dd r_*/\dd r=(r^2+a^2)/\Delta$, and $x_*$ is the optical coordinate of Ref.~\cite{Keshet:2007nv}, defined by
\begin{equation}
 \frac{\dd x_*}{\dd r}
 =\frac{\sqrt{(r^2+a^2)^2-a^2\Delta}}{\Delta}.
 \label{eq:optical-coordinate}
\end{equation}
The square root is positive in the real exterior.

To leading exponential order the radial solutions are $\exp(\pm N\kappa_{\rm H}\mathcal X)$.
Near the horizon both coordinates behave as $\mathcal X=(2\kappa_{\rm H})^{-1}\ln x+C_{\mathcal X}+o(1)$, where the constant $C_{\mathcal X}$ equals $C_{\rm H}$ of \eqref{eq:CH-residue-normalization} for $\mathcal X=r_*$.
The regular solution starts as $x^{(N-s)/2}$ and is therefore the growing one [see \eqref{eq:main-regular-series}].
Therefore, at a real exterior radius,
\begin{equation}
 \lim_{N\to\infty}\frac1N\ln|Q_N(r)|=\kappa_{\rm H}[\mathcal X(r)-C_{\mathcal X}].
 \label{eq:regular-growth}
\end{equation}

With \eqref{eq:rate-split} this gives
\begin{align}
\begin{aligned}
 \gamma(r)&=\Gamma_F+2\kappa_{\rm H}[\mathcal X(r)-C_{\mathcal X}],\\
 \Gamma_F&=\limsup_{N\to\infty}\frac1N\ln|F_N^{(-)}|,
\end{aligned}
 \label{eq:rate-decomposition}
\end{align}
and hence
\begin{equation}
 \frac{\dd\gamma}{\dd r}=2\kappa_{\rm H}\frac{\dd \mathcal X}{\dd r}.
 \label{eq:rate-slope}
\end{equation}
The radial equation thus fixes the dependence of the rate on the radius, and the zero of the rate is determined by $C_{\mathcal X}$ and $\Gamma_F$ for each spin and angular branch.

\subsection{Contour representation and bound for the obstruction}
\label{sec:obstruction-bound}
To estimate $\Gamma_F$, we use an exact representation of the obstruction $F_N^{(-)}$.
It follows from writing the solution with the smaller exponent at the horizon, $-(N+s)/2$, in two ways and comparing the coefficients of its logarithmic term.

The first way is reduction of order.
By Abel's identity, the Wronskian with respect to $x$ of two solutions of \eqref{eq:Frob-polynomial-radial} is proportional to $[x(1+x)]^{-(s+1)}$, so that
\begin{equation}
 \tilde Q_N\coloneqq Q_N\int\frac{\dd x}{[x(1+x)]^{s+1}Q_N^2}
 \label{eq:second-solution}
\end{equation}
is a solution independent of $Q_N$.
By \eqref{eq:main-regular-series}, $Q_N$ is $x^{(N-s)/2}$ times a function that is analytic and equal to unity at $x=0$, so that the integrand has the expansion
\begin{equation}
 \frac{1}{[x(1+x)]^{s+1}Q_N^2}
 =\frac{1}{x^{N+1}}\sum_{q=0}^\infty b_{q}x^{q},\qquad b_0=1,
 \label{eq:integrand-expansion}
\end{equation}
which converges near $x=0$.
We integrate it term by term to obtain $\tilde Q_N$ in \eqref{eq:second-solution}.
The terms with $q\ne N$ give the powers $b_{q}x^{q-N}/(q-N)$, and the term with $q=N$ alone gives a logarithm, $b_N\ln x$.
The leading term comes from $q=0$: the integral gives $x^{-N}/(-N)$, and multiplication by $Q_N=x^{(N-s)/2}[1+\order{x}]$ gives $-x^{-(N+s)/2}/N$.
Multiplying by $-N$ to make this leading coefficient unity, we obtain
\begin{equation}
 -N\tilde Q_N=x^{-(N+s)/2}[1+\order{x}]-Nb_NQ_N\ln x,
 \label{eq:second-solution-log}
\end{equation}
where the bracket is a power series in $x$.
The factor $-N$ fixes only the coefficient of the leading power $x^{-(N+s)/2}$; the constant of integration in \eqref{eq:second-solution} remains free.
Changing it adds a constant multiple of $Q_N=x^{(N-s)/2}[1+\order{x}]$ to $\tilde Q_N$, which starts $N$ powers above the leading power, at the term $x^N$ in the bracket.
It thus changes the coefficient of $x^{(N-s)/2}$, but neither the leading coefficient nor the coefficient $b_N$ of the logarithmic term.

The second way is the Frobenius method.
Let $\mathcal L_\omega$ denote the operator on the left-hand side of \eqref{eq:Frob-polynomial-radial} acting on $R$ divided by $d^2$.
Namely, with $\Delta=x(1+x)d^2$, the operator reads
\begin{align}
 \mathcal L_\omega={}&x^2(1+x)^2\frac{\dd^2}{\dd x^2}\notag\\
 &+(s+1)\,x(1+x)(1+2x)\frac{\dd}{\dd x}+\frac{V}{d^2}.
 \label{eq:radial-x}
\end{align}
At $\omega_n$ with $n=s-N$, the exponents \eqref{eq:exponents} are $\rho^{\rm in}=-(N+s)/2$ and $\rho^{\rm out}=(N-s)/2$, so that the coefficient $I(\rho^{\rm in}+p+1)=(p+1)(p+1-N)$ of $c_{p+1}^{\rm in}$ in the recurrence \eqref{eq:main-Frobenius-recurrence} vanishes at $p=N-1$.
At this order the recurrence does not contain $c_N^{\rm in}$, and its remaining terms are $F_N^{(-)}$ of \eqref{eq:main-obstruction}, which is therefore the coefficient of $x^{(N-s)/2}$ in $\mathcal L_{\omega_n}$ applied to the series $e^{-ikC_{\rm H}}e^{i\vartheta}x^{\sigma_{\rm in}}\sum_{p}c_p^{\rm in}x^p=x^{-(N+s)/2}[1+\order{x}]$, since $e^{-i\vartheta}\mathcal L_\omega(e^{i\vartheta}x^u)=(1+x)[I(\rho^{\rm out}+u)+g(u)x+h(u+1)x^2]x^u$ and $e^{-ikC_{\rm H}}e^{i\vartheta}x^{-\rho^{\rm out}}$ is analytic and equal to unity at $x=0$~\cite{Motohashi:2026tmy}.
For $F_N^{(-)}\ne0$ the power series alone is therefore not a solution, and, as in the general Frobenius theory for two exponents that differ by an integer, the solution takes the form
\begin{equation}
 R=x^{-(N+s)/2}[1+\order{x}]+CQ_N\ln x
 \label{eq:frobenius-log}
\end{equation}
with a constant $C$.

To find $C$, we apply $\mathcal L_{\omega_n}$ to \eqref{eq:frobenius-log}.
Since $R$ is a solution, $\mathcal L_{\omega_n}R=0$, so the coefficient of every power of $x$ in $\mathcal L_{\omega_n}R$ must vanish.
The leading contribution $F_N^{(-)}x^{(N-s)/2}$ from the power series should be canceled by the contribution from the logarithmic term $\mathcal L_{\omega_n}(CQ_N\ln x)$.

Let us compute the contribution from the logarithmic term.
For any function $f(x)$, the derivatives of $\ln x$ produce no logarithm, so that
\begin{align}
 \mathcal L_\omega(f\ln x)={}&(\mathcal L_\omega f)\ln x+(1+x)^2(2xf'-f)\notag\\
 &+(s+1)(1+x)(1+2x)f,
 \label{eq:log-term-action}
\end{align}
where the prime denotes $\dd/\dd x$.
We take $f=Q_N=x^{\rho^{\rm out}}[1+\order{x}]$ at $\omega_n$.
The first term vanishes because $Q_N$ is a solution.
The remaining terms start as $2xQ_N'+sQ_N=(2\rho^{\rm out}+s)x^{\rho^{\rm out}}[1+\order{x}]$ at $x\to0$, with the leading coefficient $2\rho^{\rm out}+s=\rho^{\rm out}-\rho^{\rm in}=N$ because $\rho^{\rm in}+\rho^{\rm out}=-s$ by \eqref{eq:exponents}.
Multiplying by $C$, we obtain
\begin{equation}
 \mathcal L_{\omega_n}(CQ_N\ln x)=CNx^{(N-s)/2}+\order{x^{(N-s)/2+1}},
 \label{eq:log-term-leading}
\end{equation}
which contains no logarithm.
The contributions from the power series and the logarithmic term to the order $x^{(N-s)/2}$ must cancel, i.e., $F_N^{(-)}+NC=0$, which gives \begin{equation}
C=-F_N^{(-)}/N.
\end{equation}

\begin{figure*}[t]
 \centering
 \includegraphics[width=.8\textwidth]{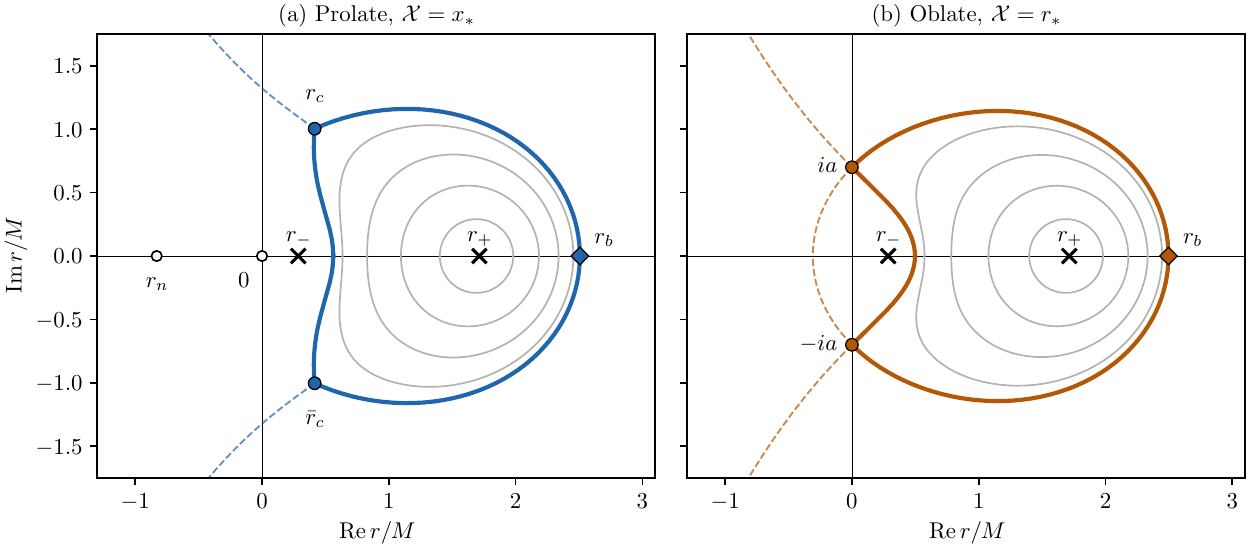}
 \caption{Level curves of $\Re\mathcal X$ in the complex $r$ plane at $a/M=0.7$ for (a) the prolate branch and (b) the oblate branch.
 Crosses mark the horizons $r_\pm$.
 Thin gray curves are level curves around $r_+$ at levels $0.2M$, $0.7M$, $1.5M$, and $3M$ below the critical level; they serve as contours in \eqref{eq:obstruction-contour}.
 The thick curve is the critical level curve $\Re\mathcal X=\Re\mathcal X(r_t)$: it passes through the critical points $r_t$ and $\bar r_t$ (filled circles; $r_c$ and $\bar r_c$ in (a), $\pm ia$ in (b)), encloses $r_+$, excludes $r_-$, and meets the real exterior axis at the bounce radius $r_b$ (diamond).
 Dashed curves are the other branches of the critical level set.
 In (a) the two real zeros of $\dd x_*/\dd r$, $r=0$ and the negative root $r=r_n<0$ of $r^3+a^2r+2Ma^2=0$ (open circles), lie outside the closed curve.}
 \label{fig:level-curves}
\end{figure*}

The expressions \eqref{eq:second-solution-log} and \eqref{eq:frobenius-log} are both solutions that start as $x^{-(N+s)/2}$ with unit coefficient.
Their difference is a solution without the term $x^{-(N+s)/2}$, and hence a constant multiple of $Q_N$.
This multiple starts at $x^{(N-s)/2}=x^{-(N+s)/2}x^N$, that is, at the term $c_N^{\rm in}x^N$ in the bracket of \eqref{eq:frobenius-log}, $N$ powers above the leading term; the terms below it, $c_p^{\rm in}$ with $p\le N-1$, are fixed by the recurrence \eqref{eq:main-Frobenius-recurrence} with $c_0^{\rm in}=1$ and are common to the two expressions.
The coefficient $c_N^{\rm in}$ itself is an arbitrary constant, distinct from $b_N$ and $C$: it is not fixed because the recurrence at this order does not contain it, as noted above \eqref{eq:frobenius-log}, and it plays the role of the constant of integration in \eqref{eq:second-solution}.
Adding a multiple of $Q_N$ is thus the only freedom once the leading coefficient is fixed, and it leaves the coefficient of $Q_N\ln x$ unchanged because $Q_N$ contains no logarithm.
The coefficients of $Q_N\ln x$ in the two expressions \eqref{eq:second-solution-log} and \eqref{eq:frobenius-log} are therefore equal, $-Nb_N=C=-F_N^{(-)}/N$, that is, 
\begin{equation}
F_N^{(-)}=N^2b_N.
\end{equation}

Since $b_N$ is the coefficient of $x^{-1}$ in \eqref{eq:integrand-expansion}, Cauchy's formula gives
\begin{equation}
 F_N^{(-)}=\frac{N^2}{2\pi i}\oint
 \frac{\dd x}{[x(1+x)]^{s+1}\,Q_N^2},
 \label{eq:obstruction-contour}
\end{equation}
where the contour is any positively oriented simple closed curve that encloses $x=0$, excludes $x=-1$, and passes through no pole of the integrand.
Near $x=0$, the squared solution $Q_N^2$ has an integer leading power by \eqref{eq:main-regular-series}, so the integrand is single-valued.
The inner horizon $r_-$ ($x=-1$) is a regular singular point of \eqref{eq:Frob-polynomial-radial}, with Frobenius exponents $\nu_-$ and $-s-\nu_-$, where $\nu_-=iK(r_-)/\Delta'(r_-)$.
These exponents can be noninteger, so the integrand can have a branch point at $x=-1$.
Zeros of $Q_N$ inside the contour give double poles with zero residue and do not change the integral.
The identity~\eqref{eq:obstruction-contour} holds at finite $N$; the same identity holds on the upper sequence for $F_N^{(+)}$, with $R^{\rm in}(\omega_n,r)$ normalized in the same way.

We now choose a contour in \eqref{eq:obstruction-contour} to obtain an upper bound on the obstruction rate $\Gamma_F$.
We assume that the growing WKB form $Q_N\propto\exp\{N\kappa_{\rm H}[\mathcal X-C_{\mathcal X}]\}$ underlying \eqref{eq:regular-growth} extends to complex $r$.
The modulus of the integrand is $\exp\{-2N\kappa_{\rm H}[\Re\mathcal X-C_{\mathcal X}]\}$ to leading exponential order.
On a closed level curve $\Re\mathcal X=L$, a uniform estimate of this form gives a smaller upper bound for larger $L$.
We therefore seek the highest level whose closed curve encloses $r_+$ and excludes $r_-$.

Figure~\ref{fig:level-curves} shows the level curves of $\Re\mathcal X$ in the complex $r$ plane at $a/M=0.7$.
Near the outer horizon $\Re\mathcal X\simeq(2\kappa_{\rm H})^{-1}\ln|x|$ tends to $-\infty$, so that the level curves are small closed curves around $r_+$ (thin gray curves in Fig.~\ref{fig:level-curves}).
With increasing level they expand, and they remain closed curves around $r_+$ until the level reaches the value $\Re\mathcal X(r_t)$ at a critical point $r_t$, where $\dd\mathcal X/\dd r=0$ (filled circles).
The level curve through the critical points is the critical level curve (thick curve); above its level, the level set is no longer a closed curve around $r_+$ that excludes $r_-$ (dashed curves).

For each fixed level $L$ below the critical value, we take the closed level curve $\Re\mathcal X=L$ that encloses $r_+$ and excludes $r_-$.
We assume that the growing WKB form gives the uniform lower bound $|Q_N|\ge\exp\{N\kappa_{\rm H}[L-C_{\mathcal X}]+o(N)\}$ on this contour.
The integral is then bounded in modulus by $\exp\{-2N\kappa_{\rm H}[L-C_{\mathcal X}]+o(N)\}$, giving $\Gamma_F\le 2\kappa_{\rm H}(C_{\mathcal X}-L)$ at fixed $L$.
Taking $L$ up to the critical value from below tightens this upper bound to
\begin{equation}
 \Gamma_F\le2\kappa_{\rm H}[C_{\mathcal X}-\Re \mathcal X(r_t)].
 \label{eq:obstruction-bound}
\end{equation}

Let us determine the critical points.
Using \eqref{eq:tortoise} and \eqref{eq:optical-coordinate} and factoring the prolate radicand, we obtain
\begin{equation}
 \frac{\dd\mathcal X}{\dd r}=
 \begin{cases}
  \dfrac{\sqrt{r(r^3+a^2r+2Ma^2)}}{\Delta} & \text{(prolate)},\\[6pt]
  \dfrac{r^2+a^2}{\Delta} & \text{(oblate)}.
 \end{cases}
 \label{eq:critical-coordinate-derivatives}
\end{equation}
For $0<a<M$, the oblate derivative has simple zeros at $r=\pm ia$, so these points are saddles of $\Re r_*$.
On the prolate branch, the derivative vanishes at $r=0$ and at the three roots of $r^3+a^2r+2Ma^2=0$.
The cubic is strictly increasing on the real axis and is positive at $r=0$, so it has one negative real root $r_n$ and a complex-conjugate pair $r_c,\bar r_c$, with $\Im r_c>0$.
All four prolate zeros are branch points of $x_*$.

We traced the level curves numerically to determine which zeros of $\dd\mathcal X/\dd r$ in \eqref{eq:critical-coordinate-derivatives} lie on the critical level curve.
For both branches at every sampled spin with $a>0$, the critical level curve is a closed curve through two complex-conjugate critical points that encloses $r_+$ and excludes $r_-$.
On the prolate branch, the two real zeros lie outside this curve [open circles in Fig.~\ref{fig:level-curves}(a)].
The critical level curve intersects the exterior real axis at a single radius (diamond), which gives the estimate of the convergence radius in Sec.~\ref{sec:convergence-estimate}.

\subsection{Estimate of the convergence radius}
\label{sec:convergence-estimate}
The contour estimate \eqref{eq:obstruction-bound} bounds the exponential growth rate $\Gamma_F$ of the obstruction $F_N^{(-)}$.
This obstruction fixes the coefficient $C=-F_N^{(-)}/N$ of $Q_N\ln x$ in the second horizon solution \eqref{eq:frobenius-log}.
The value of $\Re\mathcal X$ at the two critical points sets the upper bound in \eqref{eq:obstruction-bound}.
Differentiating the growing WKB exponential twice gives the terms $N^2\kappa_{\rm H}^2(\mathcal X')^2$ and $N\kappa_{\rm H}\mathcal X''$ multiplying that exponential.
As $\mathcal X'$ tends to zero at a critical point, the term proportional to $N$ can become comparable to the term proportional to $N^2$, so the single-exponential approximation loses uniform validity near the point.
Determining whether the bound is attained requires evaluating the contribution to the contour integral \eqref{eq:obstruction-contour} from the neighborhood of each of the two critical points.
These two complex contributions can interfere destructively for some $N$, depending on their relative phase.
Since $\Gamma_F$ is a limit superior, equality holds if $N^{-1}\ln|F_N^{(-)}|$ approaches the right-hand side of \eqref{eq:obstruction-bound} along a sequence of indices tending to infinity.

We thus assume equality in \eqref{eq:obstruction-bound} and test this assumption numerically in Sec.~\ref{sec:optical-comparison}.
Substituting this equality into \eqref{eq:rate-decomposition} gives
\begin{equation}
 \gamma(r)=2\kappa_{\rm H}[\mathcal X(r)-\Re \mathcal X(r_t)],
 \label{eq:rate-estimate}
\end{equation}
from which $C_{\mathcal X}$ and the additive constant of $\mathcal X$ have dropped out.

With this estimated rate, the root test gives convergence of the sum of the equal-radius residues over the Matsubara index for $r_+<r<r_b$ and divergence for $r>r_b$, where the convergence radius $r_b$ is the real exterior radius at which the critical level curve crosses the real axis, i.e.,
\begin{equation}
\begin{aligned}
 r_*(r_{b,\rm oblate})&=\Re r_*(ia),\\
 x_*(r_{b,\rm prolate})&=\Re x_*(r_c),
\end{aligned}
 \label{eq:bounce-radii}
\end{equation}
where $x_*$ is continued from the real exterior to $r_c$ through the upper half-plane, so that the square root keeps the branch that is positive on the real exterior; winding around a horizon changes only $\Im x_*$.
The convergence for $r<r_b$ follows already from the bound \eqref{eq:obstruction-bound}; equality is needed only for the divergence for $r>r_b$.
At $r=r_b$ itself the root test is inconclusive.
The radii \eqref{eq:bounce-radii} coincide with the bounce radii that bound the QNM convergence regions in Refs.~\cite{Arnaudo:2026gtd,Ciattaglia:2026uie}, as discussed in Sec.~\ref{sec:bounce-relation}, and we call $r_b$ the bounce radius.

We derive and test the estimate for the lower sequence with $s=-2$ and $m=2$ on the two angular eigenvalue sequences considered.
The leading action $\mathcal X$, the critical points, and hence $r_b$ depend only on the class \eqref{eq:angular-branch-classes} of the angular eigenvalue: they do not contain $\ell$, $m$, $s$, or the subleading terms of ${}_sA_{\ell m}$.
Under the assumptions stated here, the bound \eqref{eq:obstruction-bound}, and with it the convergence for $r<r_b$, therefore applies to every eigenvalue sequence of the same class, whatever its spherical label.
Divergence for $r>r_b$ also requires saturation of the bound.
In Sec.~\ref{sec:optical-comparison} we test this assumption for the two angular branches with $s=-2$ and $m=2$.

The estimate uses the leading behavior of the angular eigenvalue stated above, the geometry of the level curves, which we verified numerically at the sampled spins, the leading-order form of $Q_N$ on the complex level curves below the critical level, and equality in \eqref{eq:obstruction-bound}; we do not bound the remainders.
On both branches two conjugate critical points lie on the critical level.
If their contributions on the prolate branch are comparable in magnitude, interference can produce a bounded oscillatory factor in $F_N^{(-)}$.
The estimate refers to a fixed spin $0<a<M$ and is not uniform as $a\to0$ or $a\to M$.
At $a=0$ the critical points merge with the singular point $r=0$ of the radial equation; the formal limit of \eqref{eq:bounce-radii} is $r_*(r_b)=0$, that is, $r_b/M=2[1+W_0(e^{-1})]$ with the principal Lambert function $W_0$, the radius that bounds the QNM convergence region in Schwarzschild~\cite{Leaver:1986gd,Andersson:1996cm,Casals:2011aa,Arnaudo:2025uos,Arnaudo:2026tcy,DeAmicis:2026wqd}.

\begin{figure}[t]
 \centering
 \includegraphics[width=\columnwidth]{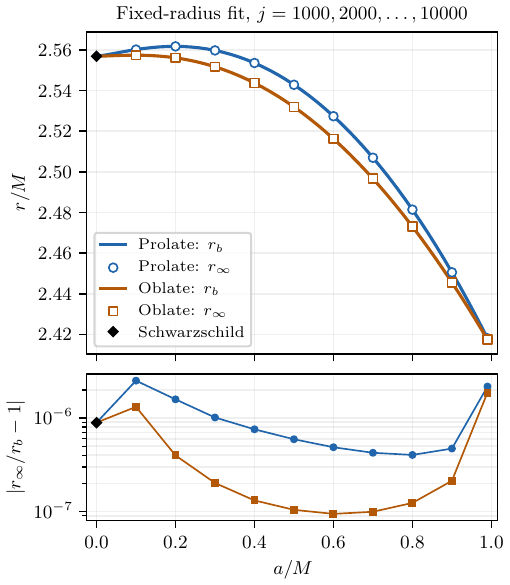}
 \caption{Spin dependence of the Matsubara convergence radii estimated for the lower sequence with $s=-2$ and $m=2$.
 We use the fixed-radius fit \eqref{eq:fixed-radius-fit} to estimate $r_\infty$ at $a/M=0,0.1,\ldots,0.9$, and $0.99$.
 At nonzero spin, circles and squares denote the prolate and specified oblate branches, respectively.
 The black diamond denotes the common spherical Schwarzschild result.
 Every point uses the same ten indices $j=1000,2000,\ldots,10000$ ($N=j+1$).
 The solid curves show the leading-order radii $r_b$ of \eqref{eq:bounce-radii}, which coincide with the bounce radii~\cite{Arnaudo:2026gtd,Ciattaglia:2026uie}.
 The lower panel shows the absolute relative difference $|r_\infty/r_b-1|$ on a logarithmic scale; the lines join both branches to the common Schwarzschild point.}
 \label{fig:mm-spin-radius}
\end{figure}

\subsection{Numerical tests of the estimate}
\label{sec:optical-comparison}

We test the radial dependence of the growth rate, the exponential rate of the obstruction, and the resulting convergence radius.
The first and third tests use the rate fitted in Sec.~\ref{sec:fixed-radius-rate} and its zero $r_\infty$, both obtained independently of the predicted bounce radius $r_b$.
The second uses the obstruction computed at the horizon.

\subsubsection{Radial slope of the growth rate}

The first test concerns the radial dependence \eqref{eq:rate-slope}.
Differentiating \eqref{eq:rate-decomposition} with respect to $r$ eliminates the obstruction rate $\Gamma_F$.
The first test therefore probes the radial growth of $Q_N$ independently of whether the bound \eqref{eq:obstruction-bound} is saturated.
We differentiate the cubic spline of the fitted $\gamma(r)$ at its zero $r_\infty$ and evaluate $\mathcal X'(r)$ at the same radius using \eqref{eq:critical-coordinate-derivatives}.
As in Table~\ref{tab:estimate-steps}, we define the relative difference as $|\mathrm{fit}/\mathrm{prediction}-1|$.
The fitted slope $\gamma'(r_\infty)$ agrees with the predicted slope $2\kappa_{\rm H}\mathcal X'(r_\infty)$ from \eqref{eq:rate-slope} within a relative difference of $6\times10^{-6}$ at all sampled spins on both branches.
The largest relative difference, $5.13\times10^{-6}$, occurs on the prolate branch at $a/M=0.99$, where $M\gamma'(r_\infty)$ and $2M\kappa_{\rm H}\mathcal X'(r_\infty)$ are $0.41493934$ and $0.41493721$, respectively.

\subsubsection{Growth rate of the obstruction}

The second test asks whether $\Gamma_F$ attains the upper bound in \eqref{eq:obstruction-bound}, as assumed in deriving \eqref{eq:rate-estimate}.
We compute $F_N^{(-)}$ from \eqref{eq:main-obstruction} and \eqref{eq:main-Frobenius-recurrence} without radial integration.
The limit superior in \eqref{eq:rate-decomposition} defines the exponential rate $\Gamma_F$ but leaves the subexponential dependence on $N$ undetermined.
By analogy with the residue model \eqref{eq:residue-model}, we assume a power-law prefactor and model $|F_N^{(-)}|$ over the sampled indices by $C_F N^{\beta_F}e^{\Gamma_F N}$, with $C_F>0$.
Taking the logarithm gives the analogue of \eqref{eq:fixed-radius-fit} for the obstruction,
\begin{equation}
 \ln|F_N^{(-)}|\simeq\Gamma_F N+\beta_F\ln N+c_F,
 \label{eq:obstruction-fit}
\end{equation}
with $c_F=\ln C_F$.
We fit all three parameters at the same ten indices as in \eqref{eq:fixed-radius-fit}, leaving $\Gamma_F$ free to test the predicted rate.
The fitted rates $\Gamma_F$ range from $-0.38$ to $1.00$ over the 21 cases (the ten spins with $a>0$ on the two branches, and $a=0$).
Across this sample, the values of $\Gamma_F$ differ from the right-hand side of \eqref{eq:obstruction-bound} by at most $1.5\times10^{-5}$ in both absolute and relative terms.
The fits are thus consistent with saturation of the bound to this accuracy.

\subsubsection{Convergence radius}

In the third test, we compare the zero $r_\infty$ of the fitted rate directly with the predicted bounce radius $r_b$.
We compute the predicted radii $r_b$ by numerical quadrature of the coordinates in \eqref{eq:bounce-radii}, which at $a/M=0.7$ gives
\begin{align}
 r_{b,\rm prolate}/M&=2.50698273979938\ldots,\notag\\
 r_{b,\rm oblate}/M&=2.49668424795024\ldots.
 \label{eq:bounce-radii-values}
\end{align}
Figure~\ref{fig:mm-spin-radius} shows this comparison over $a/M=0,0.1,\ldots,0.9,0.99$.
At $a=0$, the argument $c=a\omega$ vanishes, so there is no separate large-$|c|$ oblate branch.
The spherical $\ell=2$ Schwarzschild calculation is compared with the common limit $r_b/M=2[1+W_0(e^{-1})]$ given in Sec.~\ref{sec:residue-estimate}.
The fitted radii follow both curves, with absolute relative differences $|r_\infty/r_b-1|$ below $3\times10^{-6}$ at all sampled spins, where $r_b$ denotes the bounce radius of the corresponding branch.

The two branches remain distinct even at $a/M=0.99$, where their separation is smallest among the sampled nonzero spins.
The separation is $5.7\times10^{-4}M$ for the fitted radii and $5.8\times10^{-4}M$ for the predicted radii.
Appendices~\ref{app:fit-checks} and \ref{app:single-index-zeros} examine the sensitivity to the fit window and the approach of the single-index zeros to $r_b$.

\subsubsection{Summary and QNM comparison}

The three tests support the leading-order estimate for the two angular branches studied here.
The main sample has a spacing of 1000 in $j$, with denser sampling only at lower indices and two spins.
The tests therefore cannot establish the limit superior over the full sequence.

At $a/M=0.7$, $r_{b,\rm prolate}/M$ and $r_{b,\rm oblate}/M$ in \eqref{eq:bounce-radii-values} agree to three decimal places with the respective values $2.507$ and $2.497$ inferred from QNM amplitudes in Ref.~\cite{Ciattaglia:2026uie}.

\subsection{Upper sequence}
\label{sec:upper-sequence}

We have so far focused on the lower sequence.
We now relate the upper sequence to the lower one, first at opposite spin weights and then at fixed spin weight.
By the spin-flip conjugation of Sec.~\ref{sec:Teu}, ${}_sR^{\rm in}(\omega_n,r)=\Delta^{-s}[{}_{-s}R^{\rm out}(\omega_n^*,r)]^*$, and $\omega_n^*=\omega_{-n}$ belongs to the lower sequence of spin weight $-s$ with the same $N$~\cite{Motohashi:2026tmy}.
Applied to \eqref{eq:radial-solution-residues}, this gives
\begin{equation}
{}_sF_N^{(+)}=[{}_{-s}F_N^{(-)}]^*,
\end{equation}
when the angular eigenvalues correspond as
\begin{equation}
{}_{-s}A_{\ell m}(a\omega_n^*)=[{}_sA_{\ell m}(a\omega_n)]^*+2s,
\label{eq:upper-lower-angular-relation}
\end{equation}
and the residue formula \eqref{eq:main-residue-factorization} then gives
\begin{equation}
 \left|{}_s\mathcal R_{s+N}(r_{\rm o},r_{\rm s})\right|
 =\left[\frac{\Delta(r_{\rm s})}{\Delta(r_{\rm o})}\right]^s
 \left|{}_{-s}\mathcal R_{-s-N}(r_{\rm o},r_{\rm s})\right|.
 \label{eq:upper-lower-residue-moduli}
\end{equation}
The prefactor is independent of $N$ and equals unity at $r_{\rm o}=r_{\rm s}$.

For the numerical test we instead pair the two sequences at the same spin weight $s$.
The conjugate of the upper frequency $\omega_{s+N}$ has index $-s-N$.
To write this frequency as a lower frequency $\omega_{s-N'}$ at fixed $s$, we set $N'=N+2s$ and require $N'>0$.
Complex conjugation of the angular equation then gives, on the corresponding branch,
\begin{equation}
 {}_s A_{\ell m}(a\omega_{s+N})
 =\bigl[{}_s A_{\ell m}(a\omega_{s-N'})\bigr]^*.
 \label{eq:upper-lower-angular-relation-same-s}
\end{equation}
The shift in \eqref{eq:upper-lower-angular-relation} is absent because $s$ is unchanged.
In the radial equation, however, conjugation also reverses the sign of the terms proportional to $is$.
Thus, \eqref{eq:upper-lower-residue-moduli} relates the upper residue to a lower residue at $-s$, whereas the lower data at $s$ supply only the angular eigenvalue for our calculation.

For $s=-2$ and $m=2$, we have $N=N'+4$, so the ten lower indices $N'=1001,2001,\ldots,10001$ sampled in Sec.~\ref{sec:convergence-radius} give the upper indices $N=1005,2005,\ldots,10005$.
Using the conjugated eigenvalues \eqref{eq:upper-lower-angular-relation-same-s}, we computed the obstruction and regular radial solution directly at each upper frequency and fitted the equal-radius residues $\mathcal R_{s+N}(r,r)$.

We use the upper-sequence analogues of \eqref{eq:fixed-radius-fit} for the residues and \eqref{eq:obstruction-fit} for the obstruction.
We compare the fitted radius with $r_b$ and the fitted obstruction rate with the right-hand side of \eqref{eq:obstruction-bound}.
On the prolate sequence, the relative differences are below $3\times10^{-6}$ for the radius and $2\times10^{-5}$ for the obstruction rate at all sampled spins.

On the oblate sequence, $\ln|F_N^{(+)}|$ oscillates about the three-parameter fit $\Gamma_FN+\beta_F\ln N+c_F$, with a maximum absolute residual of about $0.72$ over the sampled spins and indices.
An oscillatory term of order unity in this logarithm contributes only $\order{1/N}$ to the rate $N^{-1}\ln|F_N^{(+)}|$, even if the oscillation persists and the prefactor in \eqref{eq:residue-model} fails to describe the data.
On this sequence, the relative differences are below $6\times10^{-5}$ for the radius and $4.4\times10^{-4}$ for the obstruction rate.

Thus, the upper-sequence data support the same leading exponential rate of the residues and the same convergence radius $r_b$ as the lower-sequence data on each branch.
The time factor shifts the rate $\kappa_{\rm H}[\mathcal X(r_{\rm o})+\mathcal X(r_{\rm s})-2\Re\mathcal X(r_t)]$ by $+\kappa_{\rm H}(t_{\rm o}-t_{\rm s})$ on the upper sequence and by $-\kappa_{\rm H}(t_{\rm o}-t_{\rm s})$ on the lower sequence.

\begin{figure*}[t]
 \centering
 \includegraphics[width=.96\textwidth]{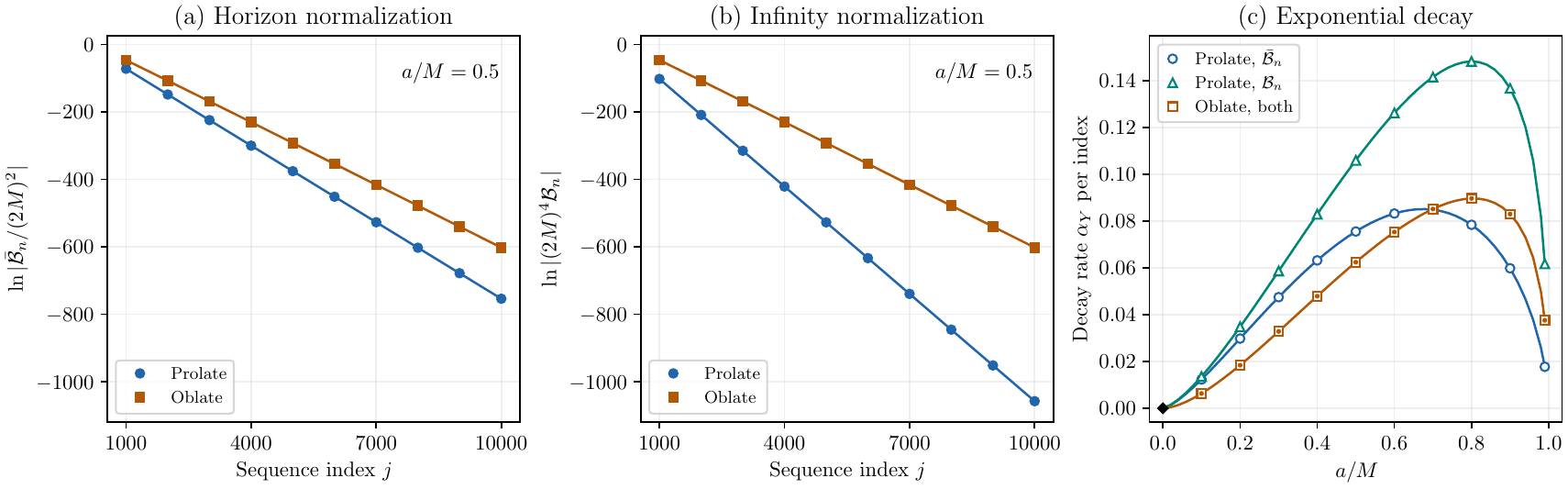}
 \caption{Lower-sequence excitation factors for $s=-2$ and $m=2$.
 Panels (a) and (b) show $\ln|\bar{\mathscr B}_n|$ and $\ln|\mathscr B_n|$, respectively, at $a/M=0.5$. The symbols show the numerical values at $j=1000,2000,\ldots,10000$, and the lines show fits to a linear combination of $N=j+1$, $\ln N$, and a constant.
 In panel (c) the symbols show the rates $\widehat\alpha_Y$ fitted with \eqref{eq:excitation-rate-fit} for $Y=\bar{\mathscr B},\mathscr B$, and the curves show the predictions of \eqref{eq:decay-rate}.
 On the oblate branch the two predictions coincide, and the fitted rates for $\bar{\mathscr B}_n$ (squares) and $\mathscr B_n$ (dots) are indistinguishable on this scale.
 The diamond denotes the Schwarzschild result.}
 \label{fig:large-index-excitation}
\end{figure*}

\subsection{Matsubara excitation factors at large index}
\label{sec:horizon-factors}

It is also possible to derive large-index estimates for the Matsubara excitation factors $\bar{\mathscr B}_n$ and $\mathscr B_n$.
On the lower sequence $n=s-N$, comparing \eqref{eq:main-residue-factorization} with \eqref{eq:mm-horizon-factor} gives
\begin{equation}
 |\bar{\mathcal B}_n|=\frac{d^{-2s}e^{-2(N-s)\kappa_{\rm H}C_{\rm H}}|F_N^{(-)}|}{2(r_+^2+a^2)N^2}.
 \label{eq:horizon-factor-exact}
\end{equation}
At fixed $M$ and $s$, the factors of $2M$ in \eqref{eq:mm-excitation-dimensionless}--\eqref{eq:mm-amplitude-dimensionless} are independent of $N$ and thus leave the exponential rates and powers of $N$ unchanged.
For $Y=\bar{\mathscr B}$ or $\mathscr B$, we define the decay rate per index by
\begin{equation}
 \alpha_Y\coloneqq-\limsup_{N\to\infty}\frac{1}{N}\ln|Y_{s-N}|,
 \label{eq:excitation-decay-rate}
\end{equation}
so that positive $\alpha_Y$ corresponds to exponential decay.
Taking the logarithm of \eqref{eq:horizon-factor-exact} and using \eqref{eq:mm-horizon-excitation-dimensionless}, we find
\begin{equation}
 \frac{\ln|\bar{\mathscr B}_{s-N}|}{N}
 =\frac{\ln|F_N^{(-)}|}{N}-2\kappa_{\rm H}C_{\rm H}
 -\frac{2\ln N}{N}+\order{N^{-1}}.
 \label{eq:horizon-factor-log}
\end{equation}
The last two terms vanish as $N\to\infty$.
Taking the limit superior and using the definition of $\Gamma_F$ in \eqref{eq:rate-decomposition} gives the exact relation
\begin{equation}
 \alpha_{\bar{\mathscr B}}=2\kappa_{\rm H}C_{\rm H}-\Gamma_F.
 \label{eq:horizon-decay-rate}
\end{equation}
This step requires neither the fit model \eqref{eq:obstruction-fit} nor saturation of \eqref{eq:obstruction-bound}.

To estimate the magnitude of $\bar{\mathscr B}_n$, we now assume that $\Gamma_F$ saturates \eqref{eq:obstruction-bound} and that the power-law prefactor in \eqref{eq:obstruction-fit} applies at large $N$.
Substitution into \eqref{eq:horizon-factor-exact} then gives
\begin{equation}
 |\bar{\mathscr B}_n|\propto N^{\beta_F-2}
 \exp\{-2N\kappa_{\rm H}[\Re\mathcal X(r_t)-C_{\mathcal X}+C_{\rm H}]\}.
 \label{eq:horizon-factor-asymptotics}
\end{equation}
On the oblate sequence, where $C_{\mathcal X}=C_{\rm H}$, the exponent is $-2N\kappa_{\rm H}r_*(r_b)$ with the tortoise coordinate \eqref{eq:tortoise}.

The infinity normalization requires one further assumption about the large-$N$ behavior of $D_n$.
Fix the additive constant of $\mathcal X$ by $\mathcal X-r_*\to0$ at infinity.
If the growing solution in \eqref{eq:regular-growth} matches the outgoing wave $D_n r^{-2s-1}e^{i\omega_n r_*}$ in $R^{\rm out}$ to leading exponential order, then \eqref{eq:main-regular-series} gives
\begin{equation}
\ln|\mathscr D_n|=N\kappa_{\rm H}(C_{\rm H}-C_{\mathcal X})+o(N).
 \label{eq:outgoing-amplitude-rate}
\end{equation}
Substituting this result and \eqref{eq:horizon-factor-asymptotics} into \eqref{eq:mm-excitation-dimensionless-relation} and using $\mathcal X(r_b)=\Re\mathcal X(r_t)$ from \eqref{eq:bounce-radii}, we obtain
\begin{equation}
 \ln|\mathscr B_n|=-2N\kappa_{\rm H}\mathcal X(r_b)+o(N).
 \label{eq:infinity-factor-rate}
\end{equation}
The fixed-radius estimate alone does not establish this matching or determine the power of $N$ in $\mathscr B_n$.

The decay rates themselves do not require the power-law prefactor in \eqref{eq:obstruction-fit}.
Saturation of \eqref{eq:obstruction-bound} fixes $\alpha_{\bar{\mathscr B}}$ through \eqref{eq:horizon-decay-rate}.
With the additional matching assumption \eqref{eq:outgoing-amplitude-rate}, the factor $\mathscr D_n^2$ in \eqref{eq:mm-excitation-dimensionless-relation} shifts this rate by $2\kappa_{\rm H}(C_{\mathcal X}-C_{\rm H})$.
Thus, \eqref{eq:excitation-decay-rate} gives
\begin{equation}
\alpha_Y=\begin{cases}
2\kappa_{\rm H}[\Re\mathcal X(r_t)-C_{\mathcal X}+C_{\rm H}] &(Y=\bar{\mathscr B}),\\
2\kappa_{\rm H}\mathcal X(r_b) &(Y=\mathscr B).
\end{cases}
\label{eq:decay-rate}
\end{equation}
In the Schwarzschild limit, both exponential decay rates vanish, so the leading exponential estimates alone do not determine whether the excitation factors grow or decay.
At the sampled nonzero spins, the predicted decay rates $\alpha_{\bar{\mathscr B}}$ and $\alpha_{\mathscr B}$ coincide on the oblate branch and range from $0.006$ to $0.090$.
On the prolate branch, $\alpha_{\bar{\mathscr B}}$ ranges from $0.012$ to $0.085$ and $\alpha_{\mathscr B}$ from $0.014$ to $0.148$.

Figure~\ref{fig:large-index-excitation} tests these estimates for the 210 lower-sequence modes used in Fig.~\ref{fig:mm-spin-radius}.
We compute $\bar{\mathscr B}_n$ with the horizon excitation factor routine of \texttt{KerrSpectrum.jl}~\cite{KerrSpectrum}.
To obtain $|\mathscr B_n|$, we determine $|\mathscr D_n|$ by radial integration and extrapolation to infinity.
Appendix~\ref{app:residue-precision} describes the extrapolation and the independent checks at representative frequencies using the Mano--Suzuki--Takasugi (MST) method.

For each of the 21 combinations of spin and angular branch, we estimate $\alpha_Y$ from the same ten indices by fitting
\begin{equation}
 \ln|Y_{s-N}|\simeq -\widehat\alpha_Y N+\widehat\beta_Y\ln N+\widehat c_Y.
 \label{eq:excitation-rate-fit}
\end{equation}
The fitted rates $\widehat\alpha_{\bar{\mathscr B}}$ and $\widehat\alpha_{\mathscr B}$ agree with the predictions of \eqref{eq:decay-rate} to within $1.5\times10^{-5}$ and $1.7\times10^{-5}$, respectively, in absolute terms.
 For $\bar{\mathscr B}_n$, the known exponential and $N^{-2}$ factors in \eqref{eq:horizon-factor-exact} simply shift the coefficients of $N$ and $\ln N$ in the fit to $\ln|F_N^{(-)}|$. The agreement therefore restates the test of $\Gamma_F$ in Sec.~\ref{sec:optical-comparison}.
To test the additional matching assumption, we fit $\ln|\mathscr D_n|$ in the same way. The coefficient of $N$ differs from $\kappa_{\rm H}(C_{\rm H}-C_{\mathcal X})$ by less than $5\times10^{-6}$ in all 21 cases.

Equation~\eqref{eq:decay-rate} also explains the separation of the two prolate curves in Fig.~\ref{fig:large-index-excitation}(c).
For $a>0$, $\dd x_*/\dd r<\dd r_*/\dd r$ and $x_*-r_*\to0$ at infinity, so $C_{\mathcal X}>C_{\rm H}$.
The infinity-normalized factor therefore decays faster on the prolate branch.
On the oblate branch $C_{\mathcal X}=C_{\rm H}$, so the two rates coincide.

\section{Bounce radii and time thresholds}
\label{sec:bounce-thresholds}

In this section, we relate the Matsubara convergence radius to the bounce radii of the QNM problem and compare the time thresholds of the Matsubara and QNM sums.
Throughout this section, both the Matsubara and QNM sums refer to the radial Green's function, with the angular factors omitted.

\subsection{Relation to the bounce radii of the QNM problem}
\label{sec:bounce-relation}

Equations~\eqref{eq:bounce-radii} coincide with conditions obtained previously for QNMs.
The prolate condition is that of the QNM excitation radius proposed in Ref.~\cite{Oshita:2026vxh}, defined by the point at which an anti-Stokes line of the radial equation in the high-overtone limit meets the real axis.
Both prolate and oblate conditions define the bounce radii of Ref.~\cite{Arnaudo:2026gtd}, where $r_*$ and $x_*$ are the tortoise coordinates of two-dimensional optical metrics that describe large-frequency radial propagation in the oblate and prolate sectors, and the bounce radii bound the convergence regions of the corresponding QNM families.
Reference~\cite{Ciattaglia:2026uie} obtained the same radii from the QNM amplitudes of the full Green's function at large damping.
For each angular class, we introduce the signed optical distance from its bounce radius,
\begin{equation}
 \xi(r)\coloneqq\mathcal X(r)-\Re\mathcal X(r_t)
 =\mathcal X(r)-\mathcal X(r_b),
 \label{eq:optical-distance}
\end{equation}
where the last equality follows from \eqref{eq:bounce-radii}.
The radial part of the QNM amplitude then grows at the rate $|\xi(r_{\rm o})|+|\xi(r_{\rm s})|$ per unit of $-\Im\omega$~\cite{Ciattaglia:2026uie}.
This rate is smallest when both the observer and the source are at $r_b$.

In Sec.~\ref{sec:residue-estimate} we obtained the same radii by estimating the growth of the lower Matsubara residues.
To see how the two problems are related, we use \eqref{eq:residue-factorization-HN} to compare the equal-radius residues at $r$ and $r_b$.
For $Q_N(r_b)\ne0$ we have
\begin{equation}
 \frac{\mathcal R_{s-N}(r,r)}{\Delta^s(r)}
 =\frac{\mathcal R_{s-N}(r_b,r_b)}{\Delta^s(r_b)}
 \left[\frac{Q_N(r)}{Q_N(r_b)}\right]^2.
 \label{eq:rate-split-bounce}
\end{equation}
The factors $\Delta^s$ are independent of $N$, and the squared ratio has exponential rate $2\kappa_{\rm H}\xi(r)$ per index by \eqref{eq:regular-growth}.
Thus, \eqref{eq:rate-decomposition} gives
\begin{equation}
 \gamma(r)=\gamma(r_b)+2\kappa_{\rm H}\xi(r),
 \label{eq:bounce-rate}
\end{equation}
with
\begin{equation}
 \gamma(r_b)=\Gamma_F-2\kappa_{\rm H}[C_{\mathcal X}-\Re\mathcal X(r_t)]\le0,
 \label{eq:bounce-rate-offset}
\end{equation}
where the inequality follows from \eqref{eq:obstruction-bound}.
Recall from Sec.~\ref{sec:growth-rate} that, at equal times, the root test implies convergence of the lower-sequence Matsubara sum for $\gamma(r)<0$ and divergence for $\gamma(r)>0$.
Since $\xi(r)<0$ for $r_+<r<r_b$, \eqref{eq:bounce-rate} gives $\gamma(r)<0$ throughout this interval, so the sum converges there.
If the bound is saturated, $\gamma(r_b)=0$ and the sum diverges for $r>r_b$.
Thus $r_0$, the zero of the limiting rate $\gamma(r)$ defined in Sec.~\ref{sec:growth-rate}, coincides with $r_b$.

For QNMs, Ref.~\cite{Ciattaglia:2026uie} assumes and numerically verifies that the radial amplitude has zero exponential rate at $r_{\rm o}=r_{\rm s}=r_b$.
For Matsubara residues, the analogous statement is equivalent to saturation of \eqref{eq:obstruction-bound}, tested in Sec.~\ref{sec:optical-comparison}.

\subsection{Time thresholds of the Matsubara and QNM sums}
\label{sec:time-thresholds}

For arbitrary exterior radii, each radial factor in \eqref{eq:residue-factorization-HN} contributes $\kappa_{\rm H}\xi(r_i)$ to the rate relative to its value at $r_b$, with $i={\rm o},{\rm s}$.
As discussed at the end of Sec.~\ref{sec:upper-sequence}, the time factor $e^{-i\omega_n(t_{\rm o}-t_{\rm s})}$ shifts the rate per index by $-\kappa_{\rm H}(t_{\rm o}-t_{\rm s})$ on the lower sequence.
Combining these contributions, we obtain the rate
\begin{equation}
 \gamma(r_b)+\kappa_{\rm H}[\xi(r_{\rm o})+\xi(r_{\rm s})-(t_{\rm o}-t_{\rm s})]
 \label{eq:lower-time-rate}
\end{equation}
for the terms $e^{-i\omega_n(t_{\rm o}-t_{\rm s})}\mathcal R_n(r_{\rm o},r_{\rm s})$ with $n=s-N$.
Since $\gamma(r_b)\le0$, at fixed source and observation events these terms decay exponentially as $N\to\infty$ for
\begin{equation}
t_{\rm o}-t_{\rm s}>\xi(r_{\rm o})+\xi(r_{\rm s}) \eqqcolon T_{\rm MM},
\label{eq:matsubara-threshold}
\end{equation}
where MM stands for Matsubara modes.
The lower Matsubara sum thus converges absolutely above $T_{\rm MM}$.
We henceforth assume saturation of \eqref{eq:obstruction-bound}, so the sum diverges below $T_{\rm MM}$ by \eqref{eq:lower-time-rate}.
The root test is inconclusive at equality.

The QNM terms decay exponentially with increasing overtone number~\cite{Arnaudo:2026gtd,Ciattaglia:2026uie} for
\begin{equation}
t_{\rm o}-t_{\rm s}>|\xi(r_{\rm o})|+|\xi(r_{\rm s})| \eqqcolon T_{\rm QNM}.
\label{eq:qnm-threshold}
\end{equation}
The QNM sum converges absolutely above $T_{\rm QNM}$ and diverges below it.
The complete prolate QNM amplitude has an additional rate that depends on the polar angles of the source and the observer~\cite{Ciattaglia:2026uie}, which is absent from the radial Green's function considered here.
We call $T_{\rm MM}$ and $T_{\rm QNM}$ the Matsubara and QNM time thresholds, respectively.

\begin{figure*}[t]
 \centering
 \includegraphics[width=.72\textwidth]{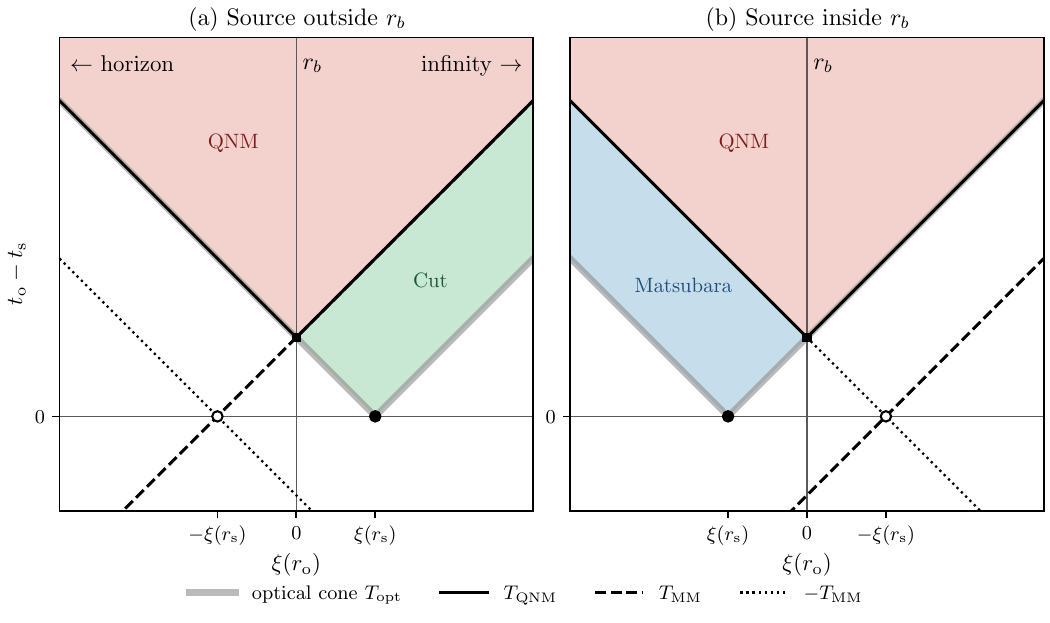}
 \caption{Time thresholds for a fixed source outside (a) or inside (b) the bounce radius.
 Each point represents a possible observation event with the optical distance $\xi(r_{\rm o})$ and the time difference $t_{\rm o}-t_{\rm s}$.
 The filled circle marks the source event $(\xi(r_{\rm s}),0)$ and the open circle its reflection across the vertical axis $r_{\rm o}=r_b$.
 The square marks the arrival of a signal from the source at $r_b$.
 With $\xi$ defined separately for each class, the optical null rays lie at exactly $45^\circ$.
 Solid line: QNM time threshold $T_{\rm QNM}$, Eq.~\eqref{eq:qnm-threshold}; dashed line: Matsubara time threshold $T_{\rm MM}$ of the lower sequence, Eq.~\eqref{eq:matsubara-threshold}; dotted line: $-T_{\rm MM}$, below which the upper Matsubara sum converges.
 The gray band marks the future null cone of the source in the optical metric.
 The QNM sum converges in the red region.
 In the blue region, both Matsubara sums converge and the QNM sum diverges.
 In the green region (``Cut''), the QNM and lower Matsubara sums diverge, and a branch-cut contribution is expected.}
 \label{fig:threshold-diagram}
\end{figure*}

Consider the observer radius $r_{\rm o}$ and the source radius $r_{\rm s}$ that enter the residue $\mathcal R_n(r_{\rm o},r_{\rm s})$.
If $r_{\rm o}\ge r_b$ and $r_{\rm s}\ge r_b$, then both $\xi(r_{\rm o})$ and $\xi(r_{\rm s})$ are nonnegative, so $T_{\rm MM}=T_{\rm QNM}$.
If either radius lies inside $r_b$, the lower Matsubara sum converges and the QNM sum diverges for $T_{\rm MM}<t_{\rm o}-t_{\rm s}<T_{\rm QNM}$.
More specifically, $T_{\rm QNM}-T_{\rm MM}$ equals the sum of $2|\xi(r_i)|$ over the radii $r_i<r_b$, with $i={\rm o},{\rm s}$.
Thus, each radial contribution to $T_{\rm QNM}$ is minimized at $r_b$, whereas its counterpart in $T_{\rm MM}$ changes sign there.
We defer the upper sequence of $G^{\rm out}$ to Sec.~\ref{sec:both-sequences}.

The null rays of the two optical metrics~\cite{Arnaudo:2026gtd} represent the large-frequency radial characteristics.
Their different slopes in the $(t,r)$ plane correspond to different paths in the same Kerr spacetime.
The prolate rays $\dd t=\pm\dd x_*$ are projections of equatorial null geodesics with zero axial angular momentum, whose azimuth changes through frame dragging.
The oblate rays $\dd t=\pm\dd r_*$ follow null geodesics on the rotation axis.

The optical spacetime diagram in Fig.~\ref{fig:threshold-diagram} relates propagation along these null rays to the time thresholds $T_{\rm MM}$ and $T_{\rm QNM}$ in the $(\xi(r_{\rm o}),t_{\rm o}-t_{\rm s})$ plane.
In each panel, we fix the source event $(r_{\rm s},t_{\rm s})$ (filled circle) and vary the observation event $(r_{\rm o},t_{\rm o})$.
The horizontal coordinate is $\xi=x_*-x_*(r_b)$ for prolate and $\xi=r_*-r_*(r_b)$ for oblate.
In either coordinate, $\dd t=\pm\dd\xi$, so the optical null rays are drawn at exactly $45^\circ$ on equally scaled axes.
By \eqref{eq:qnm-threshold}, $T_{\rm QNM}$ is the optical travel time from the source to $r_b$ and then to the observer.
Its graph is the future optical null cone with vertex at the square in Fig.~\ref{fig:threshold-diagram}.
By \eqref{eq:matsubara-threshold}, $T_{\rm MM}$ follows the outgoing optical null line through the reflected source at $\xi=-\xi(r_{\rm s})$ and $t=t_{\rm s}$ (open circle).
The two thresholds thus trace different rays associated with the same bounce radius.

The direct optical travel time $T_{\rm opt}$ is the coordinate time a null ray of the optical metric takes to reach $r_{\rm o}$ from $r_{\rm s}$ without reversing its radial direction.
In Fig.~\ref{fig:threshold-diagram}, the ray starts at the filled circle and follows the gray band to $t_{\rm o}-t_{\rm s}=T_{\rm opt}$ at the observer radius.
Integrating $\dd t=\pm\dd\xi$ and using \eqref{eq:optical-distance}, we find
\begin{equation}
\begin{aligned}
 T_{\rm opt}&\coloneqq|\mathcal X(r_{\rm o})-\mathcal X(r_{\rm s})|\\
 &=|\xi(r_{\rm o})-\xi(r_{\rm s})|.
\end{aligned}
 \label{eq:optical-travel-time}
\end{equation}

Combining \eqref{eq:matsubara-threshold} and \eqref{eq:qnm-threshold} with \eqref{eq:optical-travel-time}, we obtain for both angular classes
\begin{equation}
\begin{aligned}
 T_{\rm QNM}&=\max(T_{\rm opt},|T_{\rm MM}|),\\
 T_{\rm MM}&=T_{\rm opt}+2\min[\xi(r_{\rm o}),\xi(r_{\rm s})].
\end{aligned}
 \label{eq:threshold-light-cone}
\end{equation}
The direct ray crosses $r_b$ for radii on opposite sides, giving $T_{\rm QNM}=T_{\rm opt}$.
For radii strictly on the same side, $T_{\rm QNM}>T_{\rm opt}$.
If $\min(r_{\rm o},r_{\rm s})\le r_b$, then $T_{\rm MM}\le T_{\rm opt}$ and the lower Matsubara sum converges for $t_{\rm o}-t_{\rm s}>T_{\rm opt}$.

For $r_{\rm o},r_{\rm s}>r_b$, the green region in Fig.~\ref{fig:threshold-diagram}(a) spans $T_{\rm opt}<t_{\rm o}-t_{\rm s}<T_{\rm MM}=T_{\rm QNM}$.
We label it ``Cut'' following Refs.~\cite{Arnaudo:2026tcy,Arnaudo:2026gtd}.
Su et al.~\cite{Su:2026fvj} reconstructed the Schwarzschild prompt response from both imaginary-axis cuts and a small arc around $\omega=0$.
For Kerr, Su et al.~\cite{Su:2026gmp} found good agreement with time-domain simulations away from the boundaries of the prompt-response interval.
They left the exact start and end times of this interval undetermined.
We do not evaluate cut or closing-arc contributions here.

Note that the bounce radius is not a light ring: at $a=0$, $r_b\simeq2.557M$, whereas the photon sphere is at $3M$.
The light ring determines the frequencies of the weakly damped QNMs at large $\ell$~\cite{Ferrari:1984zz,Berti:2009kk}, whereas the convergence of the sum over the overtones is determined by the highly damped QNMs, whose relevant turning points $r_t$ are complex for $a>0$. The level curve through these points meets the exterior real axis at $r_b$.
In the sense of the QNM time threshold, $r_b$ takes the role that is commonly attributed to the light ring as the radius at which the QNMs are excited.

\subsection{Lower and upper Matsubara sequences}
\label{sec:both-sequences}
Let us consider the upper Matsubara sequence.
As shown in Sec.~\ref{sec:upper-sequence}, the time factor shifts the common radial rate in opposite directions on the lower and upper sequences.
For the upper sequence, $n=s+N$, the rate per index is $\kappa_{\rm H}[T_{\rm MM}+(t_{\rm o}-t_{\rm s})]$.
Below the dotted line $t_{\rm o}-t_{\rm s}=-T_{\rm MM}$ in Fig.~\ref{fig:threshold-diagram}, the terms decay exponentially as $N\to\infty$ and the upper sum converges.
Above it the sum diverges.
By \eqref{eq:matsubara-threshold}, both sums converge absolutely for
\begin{equation}
 |t_{\rm o}-t_{\rm s}|<-T_{\rm MM},
 \label{eq:matsubara-interval}
\end{equation}
which requires $T_{\rm MM}<0$.
For both radii inside $r_b$, $-T_{\rm MM}=T_{\rm QNM}$.
For $t_{\rm o}-t_{\rm s}\ge0$, both Matsubara sums then converge below this threshold and the QNM sum above it [blue and red regions inside the optical cone in Fig.~\ref{fig:threshold-diagram}(b)].
The root test is inconclusive at equality.

\begin{figure*}[t]
 \centering
 \includegraphics[width=.96\textwidth]{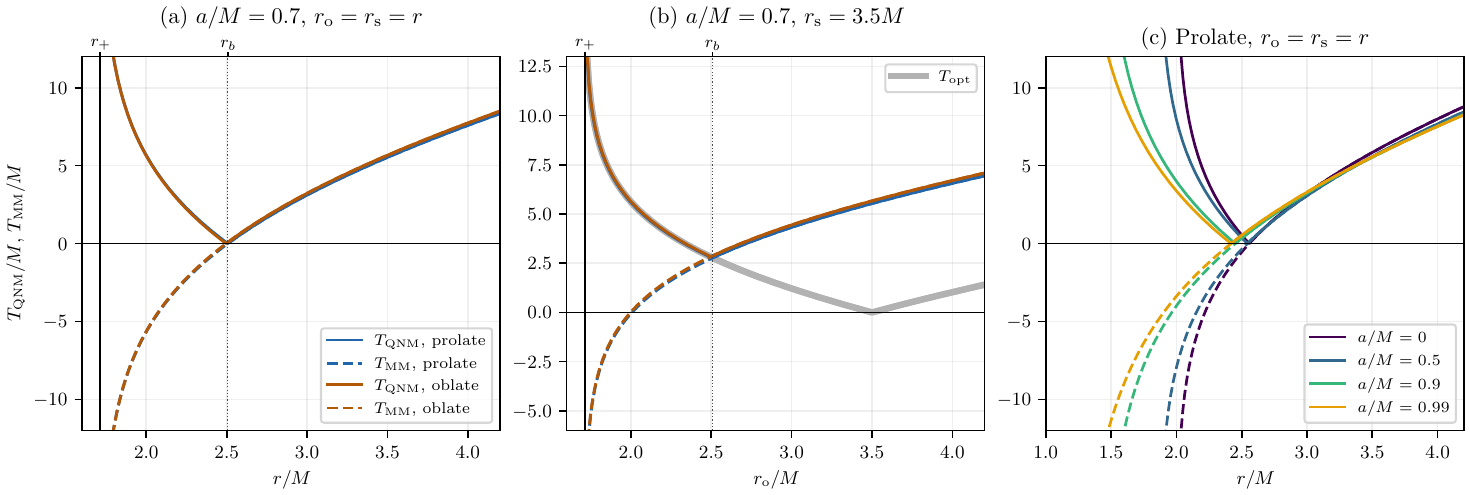}
 \caption{Time thresholds $T_{\rm QNM}$ (solid) and $T_{\rm MM}$ (dashed) of Eqs.~\eqref{eq:qnm-threshold} and \eqref{eq:matsubara-threshold} as functions of the radius.
 (a) At equal radii and $a/M=0.7$, the prolate and oblate curves nearly coincide for each threshold.
 (b) For a fixed source radius $r_{\rm s}=3.5M$ at $a/M=0.7$, we vary the observer radius.
 The gray curves for $T_{\rm opt}$ in \eqref{eq:optical-travel-time} nearly coincide for the two classes.
 (c) Equal radii for the prolate class at four spins; $a=0$ is Schwarzschild, and the oblate thresholds differ from those shown by at most $0.32M$ over the plotted range.
 In (a) and (b) the ticks at the top mark the horizon $r_+$ and the prolate bounce radius $r_b$.}
 \label{fig:time-thresholds}
\end{figure*}

\subsection{Dependence on the radius and the spin}
\label{sec:threshold-dependence}
Figure~\ref{fig:time-thresholds} shows how $T_{\rm MM}$ and $T_{\rm QNM}$ vary with radius and spin.
For equal radii [Fig.~\ref{fig:time-thresholds}(a)], $T_{\rm QNM}=2|\xi(r)|$ vanishes at $r_b$ and increases on both sides, whereas $T_{\rm MM}=2\xi(r)$ increases monotonically through zero at $r_b$.
Since $\xi\simeq(2\kappa_{\rm H})^{-1}\ln x\to-\infty$ at the horizon, $T_{\rm QNM}\to+\infty$ and $T_{\rm MM}\to-\infty$ there.
For any fixed finite time difference, the lower Matsubara sum converges and the QNM sum diverges sufficiently close to the horizon.
Figure~\ref{fig:time-thresholds}(b) shows $T_{\rm opt}$ for a source outside $r_b$, as in Fig.~\ref{fig:threshold-diagram}(a).
In Fig.~\ref{fig:time-thresholds}(c), the prolate interval $r_+<r<r_b$ widens from $0.56M$ at $a=0$ to $1.28M$ at $a/M=0.99$.
The oblate thresholds differ by at most $0.32M$ from those shown.
At $r/M=3,3.5,4$, $r>r_b$ for all four spins, so $T_{\rm MM}=T_{\rm QNM}=2\xi(r)$ for prolate.
At each radius the spread across spins is less than $8\%$ of the mean.

\subsection{Schwarzschild limit}
\label{sec:schwarzschild-limit}

\subsubsection{Comparison of the time thresholds}

Finally, we compare our convergence conditions in the Schwarzschild limit with those of Ref.~\cite{Arnaudo:2026tcy}.
At $a=0$, the prolate and oblate optical coordinates satisfy $\dd x_*=\dd r_*$ by \eqref{eq:optical-coordinate}.
In the convention of \eqref{eq:tortoise}, $r_*(r_b)=0$, so $\xi=r_*$ for both angular classes.
The optical travel time $T_{\rm opt}$ then equals the radial light-cone time $T_{\rm LC}$.
Equations~\eqref{eq:optical-travel-time}, \eqref{eq:matsubara-threshold}, and \eqref{eq:qnm-threshold} give
\begin{equation}
\begin{aligned}
 T_{\rm LC}&\coloneqq|r_*(r_{\rm o})-r_*(r_{\rm s})|,\\
 T_{\rm MM}&=r_*(r_{\rm o})+r_*(r_{\rm s}),\\
 T_{\rm QNM}&=|r_*(r_{\rm o})|+|r_*(r_{\rm s})|.
\end{aligned}
 \label{eq:radial-light-cone-time}
\end{equation}

Our QNM threshold agrees with that of Ref.~\cite{Arnaudo:2026tcy}, and our upper Matsubara sequence has the same exponential rate as in their Eq.~(52).
The discrepancy concerns the lower sequence.
For $r_{\rm o}<r_{\rm s}$, their Eq.~(56) contains the difference $r_*(r_{\rm o})-r_*(r_{\rm s})$ in the exponent and places the convergence boundary at
\begin{equation}
t_{\rm o}-t_{\rm s}=T_{\rm LC}.
\end{equation}
On the other hand, we obtain the sum of the two tortoise coordinates, placing the boundary at
\begin{equation}
t_{\rm o}-t_{\rm s}=T_{\rm MM}.
\end{equation}

To see why the two coordinates enter with the same sign, consider the radial product $R^{\rm in}(r_{\rm o})R^{\rm out}(r_{\rm s})$ in \eqref{eq:Ginout-2} for this ordering of the radii.
The key step is to take the residue before estimating the large-$N$ behavior.
At a lower Matsubara pole, \eqref{eq:radial-solution-residues} gives
\begin{equation}
 \res_{\omega=\omega_n}R^{\rm in}(\omega,r_{\rm o})
 \propto R^{\rm out}(\omega_n,r_{\rm o}).
 \label{eq:schwarzschild-ingoing-residue}
\end{equation}
Thus, both radial solutions in the residue \eqref{eq:main-residue-factorization} are outgoing.
By \eqref{eq:main-regular-series} and \eqref{eq:regular-growth}, each satisfies
\begin{equation}
 |R^{\rm out}(\omega_n,r)|=\exp[N\kappa_{\rm H}r_*(r)+o(N)].
 \label{eq:schwarzschild-outgoing-growth}
\end{equation}
Their product contributes $\kappa_{\rm H}[r_*(r_{\rm o})+r_*(r_{\rm s})]$ to the rate per index.
To find the rate of the remaining prefactor, set both radii to $r_b$. Since $r_*(r_b)=0$, neither radial solution contributes to the rate there, so the prefactor accounts for the entire rate $\gamma(r_b)$.
For Schwarzschild spacetime, we make the same saturation assumption as in Sec.~\ref{sec:time-thresholds} and test it numerically below.
Under this assumption, $\gamma(r_b)=0$ by \eqref{eq:bounce-rate-offset}.

We therefore predict the following exponential rate per index for the lower Matsubara residues before multiplication by the time factor,
\begin{equation}
\begin{aligned}
 &\limsup_{N\to\infty}\frac{1}{N}
 \ln\left|M^2\mathcal R_{s-N}(r_{\rm o},r_{\rm s})\right|\\
 &\quad=\kappa_{\rm H}[r_*(r_{\rm o})+r_*(r_{\rm s})]
 =\kappa_{\rm H}T_{\rm MM}.
\end{aligned}
 \label{eq:schwarzschild-residue-rate}
\end{equation}

We tested the rate predicted by \eqref{eq:schwarzschild-residue-rate} for $\ell=2$ at $(r_{\rm o},r_{\rm s})/M=(2.1,2.3)$, $(2.2,2.8)$, and $(2.4,2.8)$.
To estimate the left-hand side of \eqref{eq:schwarzschild-residue-rate}, we used the same unweighted least-squares method and the same ten indices $N=j+1$ ($j=1000,2000,\ldots,10000$) as in Sec.~\ref{sec:fixed-radius-rate}.
At each pair of unequal radii, we first fitted the logarithm of the residue magnitude to $gN+b\ln N+c$ as in \eqref{eq:fixed-radius-fit}, with $g$ estimating the exponential rate.
We used $N=|n|$ for the scalar and gravitational Regge--Wheeler equations and $N=|n-s|$ for the $s=-2$ Teukolsky equation.

To test the sensitivity of $g$ to the assumed $\order{N^{-1}}$ remainder in \eqref{eq:fixed-radius-fit}, we allowed a more slowly decaying correction $d/\sqrt N$ in a second fit.
The choice of power is motivated by the large-frequency expansion of the Regge--Wheeler ingoing solution [Eqs.~(3.30) and (3.34) of Ref.~\cite{Casals:2011aa}].
For scalar and gravitational perturbations, the coefficient of the outgoing wave contains a factor $(1-\alpha_1/\sqrt{\bar\nu})/\sin(2\pi\bar\nu)$, where $\bar\nu=2Mi\omega$ and $\alpha_1$ is independent of frequency.
The sine has a simple zero at each lower Matsubara pole $\bar\nu=N/2$. The numerator thus suggests a factor $1-\alpha_1\sqrt{2/N}$ in the residue, whose logarithm contributes $-\alpha_1\sqrt{2/N}+\order{N^{-1}}$.
We treated $d$ as a free parameter in all three cases. For the Teukolsky equation, the choice of the $N^{-1/2}$ correction is empirical.

Over the three radius pairs, adding $d/\sqrt N$ reduced the maximum absolute difference $|g-\kappa_{\rm H}T_{\rm MM}|$ from $1.66\times10^{-5}$ to $1.11\times10^{-6}$ for scalar Regge--Wheeler, from $4.23\times10^{-6}$ to $4.09\times10^{-7}$ for gravitational Regge--Wheeler, and from $5.25\times10^{-6}$ to $1.11\times10^{-7}$ for Teukolsky.

For comparison, the light-cone threshold inferred from Eq.~(56) of Ref.~\cite{Arnaudo:2026tcy} predicts a rate of $\kappa_{\rm H}T_{\rm LC}$.
For both fits and all three equations, $|g-\kappa_{\rm H}T_{\rm LC}|$ is approximately $1.946$, $1.203$, and $0.409$ for the three radius pairs, respectively.
For the first two radius pairs, both fits give negative rates, $g\simeq-1.346$ and $-0.359$, respectively.
These values imply that the residues decay exponentially with increasing $N$.
For the same pairs, Eq.~(56) of Ref.~\cite{Arnaudo:2026tcy} gives positive rates, $\kappa_{\rm H}T_{\rm LC}\simeq 0.599$ and $0.843$, respectively.
It therefore predicts exponential growth of the residues with $N$.
At equal times the time factor is unity, so the fitted rates imply convergence of the lower Matsubara sum for both pairs, whereas Eq.~(56) of Ref.~\cite{Arnaudo:2026tcy} implies divergence.
For the third pair, both rates are positive, but the rate predicted by Eq.~(56) of Ref.~\cite{Arnaudo:2026tcy}, $\kappa_{\rm H}T_{\rm LC}\simeq 0.447$, is about 12 times the fitted rate $g\simeq 0.037$.
Both fits thus favor the rate in \eqref{eq:schwarzschild-residue-rate}.

\begin{figure*}[t]
 \centering
 \includegraphics[width=.86\textwidth]{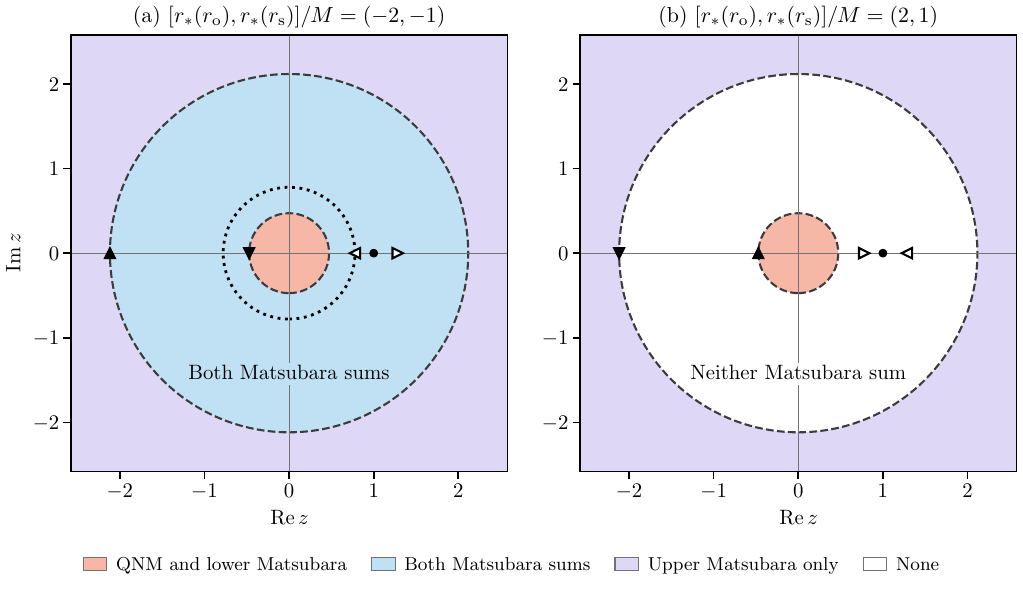}
 \caption{Convergence of the QNM and Matsubara sums in the complex $z=e^{-\kappa_{\rm H}(t_{\rm o}-t_{\rm s})}$ plane for the two Schwarzschild examples in Fig.~3 of Ref.~\cite{Arnaudo:2026tcy}.
 Both radii lie (a) inside or (b) outside $r_b$.
 The colors indicate which sums converge. The dashed circles mark the boundaries $|z|=e^{\pm 3/4}$, where the rate test is inconclusive.
 The black dotted circle in (a) marks the outer radius $e^{-1/4}$ predicted by Eq.~(56) of Ref.~\cite{Arnaudo:2026tcy}.
 As in Fig.~3 of Ref.~\cite{Arnaudo:2026tcy}, upward and downward triangles mark the future and past bouncing singularities, respectively.
 Open triangles pointing left and right mark the ingoing and outgoing light rays, respectively.
 The filled dot denotes equal times.}
 \label{fig:schwarzschild-annuli}
\end{figure*}

\subsubsection{Convergence annulus of the Matsubara series}

\nobreak Replacing $T_{\rm LC}$ by $T_{\rm MM}$ as the lower Matsubara threshold changes the radius of convergence of the lower sum in the complex $z=e^{-\kappa_{\rm H}(t_{\rm o}-t_{\rm s})}$ plane.
Figure~\ref{fig:schwarzschild-annuli} shows the resulting convergence regions for the same two pairs of radii as in Fig.~3 of Ref.~\cite{Arnaudo:2026tcy}.
To see how the two Matsubara sums form a Laurent series in $z$, consider the time factor $e^{-i\omega_n(t_{\rm o}-t_{\rm s})}=z^{-n}$.
Up to a common factor $z^{-s}$, the time factors are $z^N$ for the lower sequence and $z^{-N}$ for the upper sequence.
The lower sum thus converges inside the circle of radius $e^{-\kappa_{\rm H}T_{\rm MM}}$ and the upper sum outside the circle of radius $e^{\kappa_{\rm H}T_{\rm MM}}$.
For $T_{\rm MM}<0$, the two domains overlap in the annulus corresponding to \eqref{eq:matsubara-interval},
\begin{equation}
 e^{\kappa_{\rm H}T_{\rm MM}}<|z|<e^{-\kappa_{\rm H}T_{\rm MM}}.
 \label{eq:schwarzschild-annulus}
\end{equation}

Since the two convergence radii are reciprocals, the inversion $z\mapsto 1/z$ interchanges the lower and upper convergence boundaries.
This symmetry follows from spin-flip conjugation (Sec.~\ref{sec:upper-sequence}) and the fact that the rate in \eqref{eq:schwarzschild-residue-rate} is independent of the spin weight $s$.
Indeed, \eqref{eq:upper-lower-residue-moduli} relates the upper residue magnitude at $s$ to the lower one at $-s$ by a factor independent of $N$.
The two sequences at fixed $s$ therefore have the same exponential rate before multiplication by $z^{\pm N}$.
The boundaries inferred from Eqs.~(52) and (56) of Ref.~\cite{Arnaudo:2026tcy} lack this symmetry in general.
The product of their radii is $e^{\kappa_{\rm H}(T_{\rm MM}-T_{\rm LC})}$.

In the setup of Fig.~\ref{fig:schwarzschild-annuli}(a), $T_{\rm MM}=-3M$ and $T_{\rm LC}=M$.
For this example, Ref.~\cite{Arnaudo:2026tcy} gives an inner radius of $e^{-3/4}$ (inner dashed circle) and an outer radius of $e^{-1/4}$ (black dotted circle), whose product is $e^{-1}$.
Our result leaves the inner radius unchanged but increases the outer radius to $e^{3/4}$ (outer dashed circle), restoring the inversion symmetry.
The inner and outer radii thus equal the moduli of the past and future bouncing singularities, respectively.
The exponential rates determine only the moduli.
The alternating signs of the lower-sequence residues at consecutive indices in a separate check are consistent with a singularity on the negative real $z$ axis.

At $r_{\rm o}$, the future and past light cones of the source correspond to $t_{\rm o}-t_{\rm s}=\pm T_{\rm LC}$, respectively.
In Fig.~\ref{fig:schwarzschild-annuli}(a), $r_{\rm o}<r_{\rm s}$, so the future light cone gives the ingoing ray at $z=e^{-1/4}$ (open left-pointing triangle).
The past light cone gives the outgoing ray at $z=e^{1/4}$ (open right-pointing triangle).
Both light-cone points and the equal-time point $z=1$ lie strictly inside the blue annulus.
Thus neither light-cone point is a singularity of the Matsubara residue sum, and neither sets a convergence boundary.
The future light cone still determines the earliest possible arrival of a signal at $r_{\rm o}$.
Causality requires the retarded Green's function to vanish for $t_{\rm o}-t_{\rm s}<T_{\rm LC}$, even where the Matsubara series converges.
Convergence alone therefore cannot tell us where the series represents the retarded response.

For both radii inside $r_b$, \eqref{eq:threshold-light-cone} gives $T_{\rm MM}=-T_{\rm QNM}\le -T_{\rm opt}=-T_{\rm LC}$.
Hence the revised lower threshold leaves the division of the region $t_{\rm o}-t_{\rm s}>T_{\rm LC}$ in Ref.~\cite{Arnaudo:2026tcy} unchanged.
For $T_{\rm LC}<t_{\rm o}-t_{\rm s}<T_{\rm QNM}$ both Matsubara sums converge, and for $t_{\rm o}-t_{\rm s}>T_{\rm QNM}$ the QNM sum converges.
The QNM analysis of Ref.~\cite{Arnaudo:2026tcy} is independent of its Eq.~(56).

In Fig.~\ref{fig:schwarzschild-annuli}(b), $T_{\rm MM}=T_{\rm QNM}=3M$.
The lower Matsubara sum converges in the same disk as the QNM sum, $|z|<e^{-3/4}$, while the upper sum converges outside the larger circle, $|z|>e^{3/4}$.
Thus, neither Matsubara sum converges in the white annulus, and there is no common annulus of convergence, in agreement with the right panel of Fig.~3 of Ref.~\cite{Arnaudo:2026tcy}.

\section{Conclusion}
\label{sec:con}
In this paper, we have investigated the convergence of Matsubara mode sums for Kerr black holes.
Our results indicate that the same bounce radius $r_b$ governs the convergence of the Matsubara and QNM sums for each of the two Kerr angular branches studied here.
Using the exact Matsubara residues obtained in Paper~II~\cite{Motohashi:2026tmy} for the horizon decomposition of the radial Teukolsky Green's function, we estimated the radius at which the large-$N$ growth rate of the equal-radius residues changes sign.
For $s=-2$ and $m=2$, the radii obtained numerically on the prolate and oblate branches agree with the respective bounce radii for QNM convergence.

The radial equation fixes how the growth rate varies with radius. To locate its zero, we also need the growth rate of the Frobenius obstruction at the horizon.
Assuming that the large-index approximation for the regular solution extends to the complex contours, we obtained an upper bound on the growth rate of the obstruction.
If the bound is attained, the equal-radius growth rate is $2\kappa_{\rm H}\xi(r)$, where $\xi(r)$ is the signed optical distance from $r_b$.
Our numerical calculations support saturation of the bound on both branches.

The sign of this optical distance explains how the two mode sums complement each other near the horizon.
The lower Matsubara time threshold $T_{\rm MM}$ is the sum of the signed optical distances of the source and observer from $r_b$, whereas the radial QNM threshold $T_{\rm QNM}$ is the sum of their absolute values.
The thresholds coincide when both radii are at or outside $r_b$.
When both lie inside, $T_{\rm MM}=-T_{\rm QNM}$.
For nonnegative time differences, both Matsubara sums then converge below $T_{\rm QNM}$, and the QNM sum converges above it.
This complementarity supports the conjecture that Matsubara modes describe the near-horizon response of Kerr black holes where the QNM expansion diverges.

In the Schwarzschild limit, our convergence boundary for the lower Matsubara sum differs from that of Ref.~\cite{Arnaudo:2026tcy}.
The key to this discrepancy is a general property of Kerr radial solutions derived in Paper~I~\cite{Motohashi:2026mbn} and used in Paper~II~\cite{Motohashi:2026tmy}.
At a lower Matsubara pole, the residue of the ingoing solution is proportional to the outgoing solution.
The residue of the horizon out component thus contains an outgoing solution at each radius, so the two Schwarzschild tortoise coordinates enter the growth rate as a sum.
When both radii lie inside $r_b$, the outer radius of the convergence annulus equals the modulus of the future bouncing singularity and exceeds the light-cone value proposed in Ref.~\cite{Arnaudo:2026tcy}.
Numerical calculations for both the Regge--Wheeler and Teukolsky equations support this revision.
In particular, for two distinct radii inside $r_b$, the lower Matsubara sum converges at equal times, whereas Eq.~(56) of Ref.~\cite{Arnaudo:2026tcy} predicts divergence.
Since the leading rate is independent of the spin weight $s$, spin-flip conjugation explains why $z\mapsto 1/z$ interchanges the two Matsubara convergence boundaries.
Both light-cone points lie inside the annulus in Fig.~\ref{fig:schwarzschild-annuli}(a). The Laurent series is regular there, so its convergence alone cannot explain the vanishing of the retarded response outside the light cone.

The growth rate of the obstruction also determines the large-index exponential decay rate of the horizon-normalized Matsubara excitation factors.
With an additional matching assumption supported by our numerical results, we obtained the corresponding rate for normalization at infinity.
For nonzero rotation, normalization at infinity increases the decay rate on the prolate branch and leaves it unchanged on the oblate branch.
Both rates vanish in the Schwarzschild limit.

An analytic proof of saturation requires control of the regular solution near the complex critical points and of possible cancellations between their contributions.
Subleading terms are needed to decide convergence on the boundaries.
It remains to test the estimates for other angular branches, azimuthal numbers, and spin weights.
The central open question is how the convergent radial sums enter the causal Kerr response.
Answering it requires a contour prescription for the horizon components, an analysis of the remaining contributions including the branch cut, and the sum over angular modes.
We leave these topics for future work.

\acknowledgments
The author thanks the organizers and participants of the Second December Meeting of the Simons Collaboration on Black Holes and Strong Gravity for fruitful discussions.
The author is also grateful for the hospitality of the Kavli Institute for Theoretical Physics (KITP), where this work was completed.
This work was supported in part by JSPS KAKENHI Grant Nos.~JP22K03639 and JP26K21813, and grant NSF PHY-2309135 to KITP.
The author acknowledges access to Anthropic models through the Claude Team plan for Scientists and to OpenAI models through the ChatGPT for Academic Researchers program.
Claude and ChatGPT were used to assist with literature searches, symbolic calculations, numerical implementation, and manuscript preparation.
The author formulated the research questions, directed the analysis, critically reviewed and revised the AI-assisted calculations and manuscript, and takes full responsibility for the content of this paper.

\appendix
\renewcommand{\theequation}{\Alph{section}.\arabic{equation}}

\section{Numerical evaluation of the residues}
\label{app:residue-numerics}

This appendix describes how we computed the Matsubara residues numerically.
We used \texttt{KerrSpectrum.jl}~\cite{KerrSpectrum} for the Teukolsky residues, the horizon-normalized excitation factors, and the independent MST checks described in Appendix~\ref{app:residue-precision}.

Appendices~\ref{app:angular-eigenvalues} and \ref{app:residue-evaluation} describe the four steps for evaluating \eqref{eq:residue-factorization-HN} at equal radii on the lower sequence, $\omega=\omega_{s-N}$.
For the upper sequence we use the angular eigenvalues described in Sec.~\ref{sec:upper-sequence}.
Appendix~\ref{app:residue-precision} describes the precision checks and the calculation of the excitation factors in Sec.~\ref{sec:horizon-factors}.
Appendices~\ref{app:fit-checks} and \ref{app:single-index-zeros} test the fixed-radius fit and compare the single-index zeros with the bounce radii, respectively.

\subsection{Angular eigenvalues}
\label{app:angular-eigenvalues}

First, we solve for the angular eigenvalue at $c=a\omega_{s-N}$.
At $a=0$ we use the spherical eigenvalue directly.
For $a>0$ we use a different method for each angular branch.

On the prolate branch, we expand the angular equation in spin-weighted spherical harmonics.
We truncate the resulting five-diagonal matrix at 400 basis functions (300 for $j\le1000$ and 200 for the denser sample of Appendix~\ref{app:fit-checks}).
During preliminary branch tracking, we use the large-$|c|$ behavior to predict each successive eigenvalue by adding $a\kappa_{\rm H}$ times the index increment to the preceding eigenvalue.
We use the eigenvalue saved at each index to initialize the Rayleigh quotient iteration for complex symmetric matrices (Algorithm~4.2 of Ref.~\cite{Arbenz_2004}).

On the oblate branch, we solve Leaver's continued-fraction equation~\cite{Leaver:1985ax} with an initial truncation depth of $\max(8000,3N)$ (4000 for $j\le1000$ and 3200 for the denser sample).
We start Newton iteration independently at each index from $-c^2-2c+3$.
The coefficient of $c$ in \eqref{eq:oblate-branch} and the constant $3$ in this initial guess follow from the oblate asymptotic expansion in Ref.~\cite{Vickers:2022ivk} for the anomalous sequence with $|s|=2$, $\ell=3$, and $m=2$ on the imaginary axis.
The root lies within $0.05$ of the initial guess for $j=1000,2000,\ldots,10000$, and within $0.21$ for the lower indices $j=300,400,\ldots,1000$ used in Sec.~\ref{sec:fixed-radius-rate}.

We checked how well the initial guess isolates the selected root in nine full spectra at lower Matsubara frequencies with $100\le j\le400$ and $0.1\le a/M\le0.99$.
In each spectrum, the selected eigenvalue lies within $0.21$ of the initial guess, whereas every other eigenvalue lies more than $|c|$ away.
At $a/M=0.3$, $0.7$, and $0.9$, we also followed the root from $j=200$ to $j=800$ in steps of five.
At each step, continuation reproduced the independently selected eigenvalue.
At the other spins and at higher indices up to $j=10000$, we relied on proximity to the initial guess.

At $j=200$, we compared two paths from the spherical limit for $a/M=0.3$, $0.7$, and $0.9$.
Following the imaginary axis and then shifting to the required real part of $c$, we reach the selected oblate eigenvalue from $\ell=3$ and the prolate eigenvalue from $\ell=2$.
Following the real axis and then a line of constant real part, we reach the oblate eigenvalue from $\ell=2$ and the prolate eigenvalue from $\ell=3$.

\subsection{Obstruction and regular solution}
\label{app:residue-evaluation}

Second, we obtain the obstruction $F_N^{(-)}$ of \eqref{eq:main-obstruction} from $N-1$ steps of the recurrence \eqref{eq:main-Frobenius-recurrence}.
This step involves no truncation.

Third, we use the horizon series of the regular solution~\cite{Motohashi:2026tmy},
\begin{equation}
 R^{\rm out}(\omega_n,r)=e^{i\vartheta}\sum_{p=0}^\infty c_p^{\rm out}x^p,
 \label{eq:regular-horizon-series}
\end{equation}
with $\vartheta$ as in Sec.~\ref{sec:pole}.
The series coefficients follow from \eqref{eq:main-Frobenius-recurrence} with $A={\rm out}$.
At $x_0=0.08$, we sum the series and its derivative beyond order $N$.
For each sum we stop when the magnitudes of four consecutive terms are each below the working relative precision times the magnitude of the partial sum.
Including the prefactor and its derivative gives $R^{\rm out}$ and $dR^{\rm out}/dr$ at $r=r_++(r_+-r_-)x_0$.

Fourth, we continue these two quantities along the real axis by Taylor expansion of \eqref{eq:Frob-polynomial-radial} about successive regular points.
Each step is at most half the distance to the nearer horizon and at most $1/|\omega_n|$.
We stop each Taylor series after four consecutive terms fall below the working precision relative to the sum.
The conversion from $R^{\rm out}$ to $Q_N$ in \eqref{eq:main-regular-series} involves only an $r$-independent factor.
The horizon series \eqref{eq:regular-horizon-series} converges only for $|x|<1$, whereas the grid reaches $x\simeq5$ at $a/M=0.99$.
Taylor continuation lets us cover the entire grid in one pass for each spin, angular branch, and index $N$.
Multiple-precision arithmetic avoids overflow when $|\ln|M^2\mathcal R_n||$ reaches several thousand.
No connection to infinity is required.

We use the grid $r/M=2.38,2.39,\ldots,2.60$ and extend it down to $2.20$ at $a/M=0.99$ to bracket the single-index zero.
At each fixed index, cubic-spline interpolation in $r$ locates the zero of \eqref{eq:single-index-rate}.
At every spin and index used in Sec.~\ref{sec:convergence-radius}, we checked both that the grid values of $\gamma_N^{\rm raw}$ increase with $r$ and that the cubic spline has exactly one real zero in the grid interval. We have not examined radii outside it.

\subsection{Precision and checks of the evaluation}
\label{app:residue-precision}

All four steps above use multiple-precision arithmetic.
For the oblate continued fraction, we increase the precision from 1536 to 16384 bits as $N$ increases. Cancellation costs about 2500 digits at $j=10000$ and $a/M=0.7$. In a separate Newton iteration at fixed depth $30003$, the roots obtained with 16384 and 24576 bits agree to more than 2400 digits. This comparison tests roundoff at fixed depth and does not estimate the truncation error.

We use at least $0.25N$ decimal digits for the prolate eigenvalue (250 digits for the denser sample) and $0.08N+60$ digits for the lower-sequence radial calculation, about 860 digits at $j=10000$. In the 210 cases of the main fit, the recurrence \eqref{eq:main-Frobenius-recurrence} and the series \eqref{eq:regular-horizon-series} lose at most five and fourteen digits, respectively.

For the upper sequence of Sec.~\ref{sec:upper-sequence}, whose horizon series loses many more digits near extremality, the working precision is raised up to 1650 digits. In all 210 upper-sequence cases, increasing the precision by a factor of 1.5 leaves unchanged the values of $\ln|M^2\mathcal R_n|$ in double precision.

For the lower sequence, we recomputed the residues at $j=10000$ with 1.5 times as many digits, $x_0=0.12$, and Taylor steps of half the length.
At $a/M=0.99$, we also used 500 instead of 400 basis functions on the prolate branch and increased the precision and depth of the oblate continued fraction by factors of 1.5 and 1.25, respectively.
In all 21 cases this gives identical values of $\ln|M^2\mathcal R_n|$ in double precision, and hence identical single-index zeros.
Replacing the cubic radial interpolation by a shape-preserving interpolation changes the inferred radius by less than $10^{-6}M$.

As an independent check of the radial calculation, we also summed \eqref{eq:regular-horizon-series} at $x_0$ and integrated the equation for the logarithmic derivative $y=R'/R$ with $R=R^{\rm out}$,
\begin{align}
 y'={}&-y^2-(s+1)\frac{\Delta'}{\Delta}y\notag\\
     &-\frac{K^2-2is(r-M)K+(4is\omega r-\lambdabar)\Delta}{\Delta^2},
 \label{eq:riccati}
\end{align}
together with $(\ln R)'=y$, using an explicit Runge--Kutta method of order eight in double precision. For the main fit we used $x_0=0.08$, $\max(450,\lfloor3Nx_0\rfloor)$ terms, and a relative tolerance of $2\times10^{-10}$ for $j\ge2000$. At $j=1000$ we used $x_0=0.12$, 600 terms, and a tolerance of $2\times10^{-12}$.
For the ten indices in each of the 21 combinations of spin and angular branch in Sec.~\ref{sec:fixed-radius-rate}, the two implementations agree within $10^{-8}$ in $\ln|M^2\mathcal R_n|$, and the radii $r_\infty$ agree within $2\times10^{-12}M$.

We extended the comparison to all 763 additional cases, comprising 147 lower-index cases ($j=300,400,\ldots,900$), 388 cases from denser sampling, 18 shifted-index cases, and 210 upper-sequence cases. For the upper sequence we used the regular solution $R=R^{\rm in}$ and its horizon series. With integration settings adapted to each sample, the two implementations agree within $4\times10^{-7}$ in $\ln|M^2\mathcal R_n|$ and the single-index zeros within $10^{-10}M$.

We also checked the complex phase of the equal-radius residues by retaining the imaginary part of $\ln R$ in the independent integration.
 With the same angular eigenvalues, we evaluated the obstruction and the regular solution from a Frobenius series in $x$ without extracting $e^{i\vartheta}$.
 At $a/M=0.7$ and $0.99$, we tested both angular branches for $N=301,1001$ on the lower sequence and $N=1005$ on the upper sequence. On the lower sequence we also tested both branches at $a/M=0.7$ for $N=10001$ and the Schwarzschild case at $N=1001$.
 The absolute principal argument of the ratio of the two residues was below $4\times10^{-14}$ radians at all 453 grid points.

For all 210 lower-sequence modes in Sec.~\ref{sec:horizon-factors}, we estimate the modulus $|D_n|$ of the outgoing amplitude by radial integration and extrapolation to infinity.
 In units $M=1$ we factor out the outgoing wave by setting $U=R^{\rm out}/(r^3 e^{i\omega_n r_*})$.
 After factoring out the leading power, we evaluate the regular horizon series through order 12 at $x=10^{-5}$.
 From this starting point we integrate the radial equation for the logarithmic derivative of $U$ and for $\ln|U|$ along the real axis, with $\ln(r-r_+)$ as the independent variable.
 We extrapolate $\ln|U|$ to $1/r=0$ with a quartic polynomial in $1/r$ through $r=200,400,800,1600,3200$. The intercept estimates $\ln|D_n|$.
 Doubling the initial $x$, extending the series through order 20, reducing the relative tolerance from $2\times10^{-11}$ to $2\times10^{-12}$, and increasing all five radii by a factor of 1.5 together change $\ln|D_n|$ by less than $7\times10^{-8}$ throughout the sample.

For $s=-2$ on the lower sequence, \eqref{eq:mm-amplitude-dimensionless} gives $\mathscr D_n=(2M)^3D_n$.
 We therefore add $3\ln 2$ to the intercept obtained in units $M=1$ to get $\ln|\mathscr D_n|$.
 We then use \eqref{eq:mm-excitation-dimensionless-relation} in the form
 \begin{equation}
 \ln|\mathscr B_n|=2\ln|\mathscr D_n|+\ln|\bar{\mathscr B}_n|.
 \label{eq:log-excitation-modulus}
 \end{equation}

We independently check the extrapolation at 21 representative points using the MST connection formulas~\cite{Mano:1996vt,Mano:1996mf,Sasaki:2003xr} in the infinity-normalized excitation factor routine of \texttt{KerrSpectrum.jl}.
 We use the same angular eigenvalues and determine the renormalized angular momentum $\nu$ from a zero of the truncated tridiagonal MST determinant, checking the result in the continued-fraction equation.
 At $a/M=0.99$ we compare both branches at $j=300,400,\ldots,1000$. At $a/M=0.5$ we compare both branches at $j=300,500$ and the prolate branch at $j=1000$.
 Three of these points belong to the sample in Fig.~\ref{fig:large-index-excitation}, all at $j=1000$.
 The two methods agree within $3\times10^{-9}$ in $\ln|\mathscr D_n|$ and $6\times10^{-9}$ in $\ln|\mathscr B_n|$ at all 21 points.

\subsection{Checks of the fixed-radius fit}
\label{app:fit-checks}

We first check the fit of the obstruction in \eqref{eq:obstruction-fit}, which enters the residue through \eqref{eq:residue-factorization-HN}.
For a denser sample $j=300,310,\ldots,1000$, we add $1/N$ and $1/N^2$ terms to the fit of $\ln|F_N^{(-)}|$.
At $a/M=0.1$, the maximum absolute residual is about $2\times10^{-2}$ on the prolate branch and below $10^{-2}$ on the oblate branch.
At $a/M=0.99$ it is below $2\times10^{-4}$ on both branches.

We next test the sensitivity of the fixed-radius fit \eqref{eq:fixed-radius-fit} to the sampling of $j$.
At $a/M=0.1$, replacing the ten indices of the main fit by the nine indices $j=1500,2500,\ldots,9500$ changes $r_\infty$ by less than $2\times10^{-6}M$ on either branch.

Figure~\ref{fig:fixed-radius-rate}(c) shows the distance of the single-index zeros from $r_\infty$ on logarithmic scales.
The points lie close to straight lines.
This follows from \eqref{eq:zero-displacement}, whose logarithmic derivative is \eqref{eq:displacement-slope}.
In the sampled range the second term of \eqref{eq:displacement-slope} is small and varies only logarithmically with $N$, so the distance decreases nearly as a power of $N$ with an exponent close to $-1$.
At $a/M=0.99$ and $j=3000$ ($N=3001$), \eqref{eq:displacement-slope} gives $-1.12$ on the prolate branch and $-0.90$ on the oblate branch (where $\beta\simeq2.52$ and $\ln C\simeq3.9$).
A straight-line fit to the ten points with $j\ge1000$ gives $-1.12$ and $-0.89$.
In the sampled range, where $\beta\ln N+\ln C>0$, the sign of $\beta$ thus decides whether the approach is steeper or shallower than $1/N$.
With $\beta$, $\ln C$, and $\gamma'$ fitted at $r_\infty$, the right-hand side of \eqref{eq:zero-displacement} reproduces the distances for $j\ge1000$ within a relative difference of $2\times10^{-2}$ at all sampled spins.

The model \eqref{eq:residue-model} also remains predictive well beyond the range of indices to which it is fitted.
Fitting only the data at $j=300,400,\ldots,1000$, we predict the single-index zero at $j=10000$ to within $1.4\times10^{-4}M$ in every case.
For comparison, the zero shifts by $2.8\times10^{-3}M$ to $4.3\times10^{-2}M$ between $j=1000$ and $j=10000$ [curves in Fig.~\ref{fig:fixed-radius-rate}(c)].
The error is at most $3.4\times10^{-2}$ of this shift, attained on the prolate branch at $a/M=0.1$, and below $10^{-2}$ of it in all other cases.
This supports the form \eqref{eq:residue-model} numerically over the sampled range, although it does not prove it.

Three further checks probe the choice of fit window and fitting method.
Raising the lower end of the main fit window from $j=1000$ to $2000$, $3000$, or $5000$ changes $r_\infty$ by at most $1.6\times10^{-5}M$, attained on the prolate branch at $a/M=0.1$, and by at most $4\times10^{-6}M$ in all other cases.
The same fit applied to the lower indices $j=300,400,\ldots,1000$ gives radii within $1.8\times10^{-4}M$ of $r_\infty$.
Fitting only the first five points of the main sample ($j=1000,2000,\ldots,5000$) predicts the single-index zero at $j=10000$ within $2.1\times10^{-6}M$ in every case.
Finally, we fit the ten single-index zeros directly to a constant plus terms proportional to $1/N$ and $\ln N/N$, as suggested by \eqref{eq:zero-displacement}.
The resulting limiting radii differ from $r_\infty$ by at most $8.6\times10^{-5}M$, attained on the oblate branch at $a/M=0.99$, and by less than $2\times10^{-5}M$ for $a/M\le0.9$.

\subsection{Single-index zeros and bounce radii}
\label{app:single-index-zeros}

To check the numerical evaluation of the prolate bounce radius $r_b$ in \eqref{eq:bounce-radii}, we computed the complex integral along two paths in the upper half-plane.
The paths can be deformed into each other without crossing a singularity.
We repeated the calculation at 40 and 70 digits of precision.

Without extrapolation, the single-index zeros $\widehat r_0(j)$ at $j=10000$ agree with $r_b$ to within a relative difference of $10^{-3}$ in 19 of the 21 cases and $2.7\times10^{-3}$ in all of them.

At $a/M=0.7$, increasing $j$ through 1000, 5000, and 10000 reduces the absolute relative difference of the single-index zeros $\widehat r_0(j)$ from the prolate bounce radius to $1.48\times10^{-3}$, $2.16\times10^{-4}$, and $9.05\times10^{-5}$, respectively.
For the oblate branch the corresponding differences are $4.79\times10^{-3}$, $1.16\times10^{-3}$, and $6.25\times10^{-4}$.
At $j=10000$ the single-index zeros are $\widehat r_{0,\rm prolate}/M=2.50676$ and $\widehat r_{0,\rm oblate}/M=2.49512$.
The relative differences decrease over these three indices at every sampled spin, providing a finite-index consistency check.

At $a/M=0.99$, the single-index zeros differ more from the respective bounce radii.
The prolate relative differences at $j=1000,5000,10000$ are $9.55\times10^{-3}$, $1.60\times10^{-3}$, and $7.32\times10^{-4}$, while the oblate differences are $2.03\times10^{-2}$, $4.91\times10^{-3}$, and $2.63\times10^{-3}$.

At the same spin, the fixed-radius fit gives $r_\infty/M=2.418102$ for prolate and $2.417532$ for oblate, compared with $r_b/M=2.418107$ and $2.417528$, respectively.
The relative differences between $r_\infty$ and $r_b$ are $2.2\times10^{-6}$ and $1.9\times10^{-6}$, respectively.
Over all spins, the largest differences are $2.5\times10^{-6}$ on the prolate branch, at $a/M=0.1$, and $1.9\times10^{-6}$ on the oblate branch, at $a/M=0.99$.

Raising the lower end of the main fit window from $j=1000$ to $3000$ or $5000$ at $a/M=0.99$ gives prolate relative differences of $8.7\times10^{-7}$ or $5.4\times10^{-7}$, and oblate differences of $6.8\times10^{-7}$ or $4.1\times10^{-7}$.
At this spin the separation of $5.7\times10^{-4}M$ between the fitted radii is more than a hundred times the largest change in either radius when the lower end of the fit window is raised from $j=1000$ to $2000$, $3000$, or $5000$.
We retain the common ten-point window for the plot of the fitted radii versus spin.

\bibliography{ref}
\end{document}